\documentclass[11pt]{amsart}
\usepackage{fullpage}
\usepackage{amsmath,amssymb,amsthm,mathtools}
\usepackage[foot]{amsaddr}
\usepackage{enumitem}
\usepackage{microtype}
\usepackage{xcolor}
\definecolor{CiteRose}{RGB}{158, 55, 76}
\usepackage{tikz}
\definecolor{figblue}{RGB}{0,68,136}
\definecolor{figochre}{RGB}{205,150,30}
\definecolor{figcharcoal}{RGB}{40,40,40}
\definecolor{figrose}{RGB}{187,85,102}
\IfFormatAtLeastTF{2026-06-01}{%
  \newcommand{\newsharedtheorem}[2]{\newtheorem{#1}[theorem]{#2}}%
}{%
  \usepackage{aliascnt}
  \newcommand{\newsharedtheorem}[2]{%
    \newaliascnt{#1}{theorem}%
    \newtheorem{#1}[#1]{#2}%
    \aliascntresetthe{#1}}%
}
\usepackage{algorithm}
\usepackage{algpseudocode}
\usepackage[colorlinks=true,citecolor=CiteRose,linkcolor=figblue,urlcolor=figblue]{hyperref}
\usepackage[nameinlink,noabbrev]{cleveref}

\newtheorem{theorem}{Theorem}[section]
\newsharedtheorem{lemma}{Lemma}
\newsharedtheorem{proposition}{Proposition}
\newsharedtheorem{corollary}{Corollary}
\theoremstyle{definition}
\newsharedtheorem{definition}{Definition}
\theoremstyle{remark}
\newsharedtheorem{remark}{Remark}

\numberwithin{equation}{section}

\crefname{equation}{}{}
\crefname{theorem}{Theorem}{Theorems}
\crefname{lemma}{Lemma}{Lemmas}
\crefname{proposition}{Proposition}{Propositions}
\crefname{corollary}{Corollary}{Corollaries}
\crefname{definition}{Definition}{Definitions}
\crefname{algorithm}{Algorithm}{Algorithms}
\crefname{remark}{Remark}{Remarks}
\crefname{section}{Section}{Sections}
\crefname{subsection}{Section}{Sections}
\crefname{enumi}{}{}

\newcommand{\eps}{\varepsilon}

\newcommand{\RR}{\mathbb{R}}
\DeclareMathOperator{\cl}{cl}
\DeclareMathOperator{\NBC}{NBC}
\DeclareMathOperator{\gap}{gap}
\DeclareMathOperator{\Var}{Var}
\newcommand{\Id}{\mathrm{Id}}
\newcommand{\Lat}{\mathcal{L}}          
\newcommand{\Hy}{\mathcal{H}}           
\newcommand{\Co}{\mathcal{K}}           
\newcommand{\Ri}{\mathcal{R}}           
\newcommand{\minus}{\setminus}
\newcommand{\del}{\backslash}           
\newcommand{\defeq}{:=}       
\newcommand{\numP}{\#\mathbf{P}}
\allowdisplaybreaks

\title{An FPRAS for no-broken-circuit bases of matroids}
\author{Heng Guo}
\address[Heng Guo]{School of Informatics, University of Edinburgh, Edinburgh, United Kingdom. Email: \texttt{hguo@inf.ed.ac.uk}.}
\author{Giorgos Mousa}
\address[Giorgos Mousa]{School of Computer Science and Engineering, University of Electronic Science and Technology of China, Chengdu, China. Email: \texttt{gmousa@proton.me}.}

\begin{document}

\begin{abstract}
We show that the down-up walk on the no-broken-circuit bases of an ordered loopless matroid of rank $r$ has spectral gap $\Omega(r^{-3})$.
By self-reduction, this yields a fully polynomial randomised approximation scheme (FPRAS) for the number of no-broken-circuit bases of a matroid given by an independence oracle.
This implies an FPRAS for the number of acyclic orientations of a graph.
\end{abstract}

\maketitle

\section{Introduction}

A \emph{matroid} $M=(E,\mathcal I)$ consists of a finite ground set $E$ of size $n$ and a nonempty collection $\mathcal I$ of subsets of $E$, called \emph{independent sets}, satisfying:
\begin{itemize}
\item \emph{Downward closure:} if $S\subseteq T$ and $T\in\mathcal I$, then $S\in\mathcal I$.
\item \emph{Exchange axiom:} if $S,T\in\mathcal I$ and $|T|>|S|$, then there exists $e\in T\minus S$ with $S\cup\{e\}\in\mathcal I$.
\end{itemize}
All maximal independent sets, called \emph{bases}, have the same size $r$, the \emph{rank} of $M$.
A recent algorithmic breakthrough is the rapid mixing of the down-up (basis-exchange) walk by Anari, Liu, Oveis Gharan, and Vinzant~\cite{ALOV24},
and the corresponding fully polynomial-time randomised approximation scheme (FPRAS) for the number of bases in the independence-oracle model.
See also~\cite{CGM21,ALOVV21} for improved and optimal mixing time bounds.

The natural next question is if no-broken-circuit bases in matroids can also
be efficiently approximately counted as well. This is a classic and extensively
studied object in matroid theory, initially introduced by Whitney for
graphs~\cite{Whi32}.
The \emph{circuits} of $M$ are the minimal dependent sets.
Suppose the elements of $E$ are linearly ordered.
Then a \emph{broken circuit} is a circuit without its least element.
An independent set containing no broken circuit is called \emph{NBC}, and such a basis is an \emph{NBC basis}.

The NBC independent sets form the so-called \emph{broken-circuit complex}~\cite{Bry77,Bjo92}, which is a pure simplicial complex.
Its facets are the set $\NBC(M)$ of NBC bases.
The number of NBC independent sets of each size $0\le k\le r$ does not depend on the ordering and equals the absolute value of the corresponding coefficient of the characteristic polynomial of $M$~\cite{Rot64,Bry77,Bjo92}.

The number of NBC bases is $\numP{}$-hard to compute exactly, even in graphic matroids~\cite{Lin86,JVW90,Bry77}.
For approximate counting, whether the down-up walk on $\NBC(M)$ mixes in polynomial time is a well-known folklore open problem.
It was mentioned in two recent workshops,
the UC Santa Barbara workshop on \emph{New Tools for Optimal Mixing of Markov Chains: Spectral Independence and Entropy Decay} and the Simons Institute workshop on \emph{Geometry of Polynomials}.
It was also explicitly conjectured by Abdolazimi, Lindberg, and Oveis Gharan~\cite[Conjecture~2]{ALO23}.
See also~\cite[Section~1.4]{LLO25} for a related walk on maximal flags of flats.

To resolve this question, it is natural to try extending the analysis for the ordinary down-up walk \cite{ALOV24,CGM21}.
However, Abdolazimi, Lindberg, and Oveis Gharan~\cite{ALO23} established major barriers.
Some links of the broken-circuit complex have exponentially small spectral gap even for truncated graphic matroids~\cite[Theorem~7]{ALO23}, ruling out the local-to-global approach of~\cite{KO20,AL20,GM20}.
Moreover, unless $\mathbf{NP}=\mathbf{RP}$, there is no FPRAS for counting NBC bases containing a prescribed subset~\cite[Theorem~8]{ALO23} or weighted by an external field~\cite[Theorem~10]{ALO23}, obstructing standard self-reduction and simulated annealing.
Even finding a maximum-weight NBC basis is $\mathbf{NP}$-hard~\cite[Theorem~9]{ALO23}. 

In this paper, we give an FPRAS for NBC bases via rapidly mixing down-up walks over NBC bases, and thus resolve the folklore conjecture in the affirmative.
Suppose $M$ is loopless.
When $r\ge1$, one step of the \emph{down-up walk} from an NBC basis $B\in\NBC(M)$ proceeds as follows:
\begin{enumerate}
\item Choose $a\in B$ uniformly at random and let $I\defeq B\minus\{a\}$.
\item Choose $x$ uniformly at random from $\{x\in E\minus I:I\cup\{x\}\in\NBC(M)\}$ and move to $I\cup\{x\}$.
\end{enumerate}
Notice that the set of eligible additions in step~(2) is always nonempty because it contains $a$.

Let $P_M$ be the transition matrix of this walk and let $\pi_M$ be the uniform distribution on $\NBC(M)$.
Let $\gap(P_M)\defeq1-\lambda_2(P_M)$ denote the spectral gap of $P_M$, where $\lambda_2(P_M)$ is its second-largest eigenvalue.
For probability distributions $\mu$ and $\nu$ on a finite set $\Omega$, let $d_{\mathrm{TV}}(\mu,\nu)\defeq\frac12\sum_{x\in\Omega}|\mu(x)-\nu(x)|$ denote their total variation distance.
For $0<\eps<1$, let $t_{\mathrm{mix}}(\eps)\defeq\min\{t\ge0:d_{\mathrm{TV}}(P_M^t(B,\cdot),\pi_M)\le\eps\text{ for every }B\in\NBC(M)\}$ denote the mixing time of $P_M$.
Our first main theorem bounds the mixing time of the down-up walk.

\begin{theorem}\label{thm:gap}
Let $M$ be an ordered loopless matroid of rank $r$ on $n$ elements.
The down-up walk $P_M$ is reversible with stationary distribution $\pi_M$ and has nonnegative spectrum.
If $r\ge2$ and $b(M)\ge2$, then
\begin{align}\label{eqn:spectral-gap}
  \gap(P_M)\ge\gamma\defeq\frac{2}{r^2(r-1)},
\end{align}
and for every $0<\eps<1$,
\begin{align}\label{eqn:tmix}
  t_{\mathrm{mix}}(\eps)\le\left\lceil\frac1\gamma\left(\frac12\ln\binom{n-1}{r-1}+\ln\frac1{2\eps}\right)\right\rceil.
\end{align}
If $r\le1$ or $b(M)=1$, the chain has a single state and is already at stationarity.

Moreover, an initial NBC basis can be found with $n$ independence-oracle calls
(using the greedy construction in \Cref{cor:greedy}) and each step of the walk
can be implemented with at most $(n-r+1)^2$ calls (using the NBC membership test
in \Cref{prop:nbc-suffix}), giving a polynomial-time approximate uniform sampler
for $\NBC(M)$.
\end{theorem}

In other words, the $\eps$-mixing time in \Cref{thm:gap} is $O\bigl(r^3(n+\log(1/\eps))\bigr)$.

Using this sampler in a particular deletion sequence yields an FPRAS for $b(M)$ on general matroids. 
This simple argument also bypasses the obstacle for prescribed sequences identified in~\cite[Theorem~8]{ALO23}.

\begin{theorem}\label{thm:fpras}
There is an FPRAS for the number of NBC bases of a matroid given by an independence oracle.
More precisely, given a matroid $M$ on $n$ elements (via an independence oracle), $0<\eps\le1$, and $0<\delta<1$, the algorithm returns an estimate $\widehat b$ such that
\begin{align*}
  \Pr\bigl[(1-\eps)b(M)\le\widehat b\le(1+\eps)b(M)\bigr]\ge1-\delta
\end{align*}
in time polynomial in $n$, $1/\eps$, and $\log(1/\delta)$.
\end{theorem}

Specifically, treating each independence-oracle call as unit
time, the algorithm in \Cref{thm:fpras} runs in time $O\bigl(n+r^4
n^4(n+\log(1/\eps))\eps^{-2}\log(1/\delta)\bigr)$ on a matroid of rank $r$. We
have also obtained a near-quadratic FPRAS for NBC bases using AI tools, available at \cite{quad-fpras}, but here
we prioritise a simple and elementary proof over runtime optimisation.

Brylawski~\cite{Bry77} has shown that counting NBC independent sets reduces directly to counting NBC bases.
Thus \Cref{thm:fpras} yields the following.

\begin{corollary}\label{cor:nbc-is}
There is an FPRAS for the number of NBC independent sets of a given size $k$, as well as for the total number of NBC independent sets, of a matroid given by an independence oracle.
\end{corollary}

Stanley~\cite{Sta73} showed that the number of acyclic orientations of a multigraph $G$ is exactly the number of NBC independent sets of its graphic matroid $M(G)$.
Since independence in $M(G)$ is acyclicity, which is easy to check, \Cref{cor:nbc-is} immediately yields the following.

\begin{corollary}\label{cor:acyclic}
There is an FPRAS for the number of acyclic orientations of a multigraph.
\end{corollary}

Counting acyclic orientations exactly is $\#\mathbf{P}$-complete~\cite{Lin86},
and finding an FPRAS for general graphs has been a long-standing open
problem~\cite{AFW94,OW02,Bor04,BCT10}, previously resolved only for dense
graphs~\cite{AFW94}, a class of sparse graphs~\cite{Bor04}, and planar graphs
(via~\cite{CL26} applied to the planar dual).

More broadly, \Cref{thm:fpras,cor:nbc-is} give an FPRAS for each of several
classical problems (see also~\cite[Fact~1]{ALO23}): the absolute values of the
coefficients of the chromatic polynomial of a graph~\cite{Whi32} and of the
characteristic polynomial of a matroid~\cite{Rot64,Bry77}, the number of acyclic
orientations of a graph with a unique prescribed source~\cite[Theorem~7.3]{GZ83}
(equivalently, maximal $G$-parking functions~\cite{BCT10}), the number
of strongly connected orientations of a connected graph via the cographic
matroid~\cite{GLV19} (for which the first FPRAS was recently obtained by Chen
and Liu~\cite{CL26} via common bases of two matroids), the number of regions
of a real hyperplane arrangement~\cite{Sta07}, and the Betti numbers of the
complement of a complex hyperplane arrangement~\cite{OS80}.

\subsection{Proof overview}

The overall strategy of our proof is to induct on the rank.
We decompose the variance in the same style as \cite{JSTV04}.
However, since the standard approach of descending along links (such as
\cite{GM20}) is guaranteed to fail, we decompose via hyperplanes (flats of rank
$r-1$) instead.
Let $z$ be the least element of $E$.
Every NBC basis of a loopless matroid $M$ contains $z$.
Bj\"orner~\cite[Proposition~3.8]{Bjo82} showed that removing $z$ is a bijection between $\NBC(M)$ and $\bigsqcup_{H:\,z\notin H}\NBC(M|H)$, where $H$ denotes a hyperplane and $M|H$ is the restricted matroid on $H$. 
We call $\{z+I:I\in\NBC(M|H)\}$ the \emph{block} of $H$ and our induction is over this block decomposition.

A \emph{ridge} of $M$ is an NBC set of size $r-1$.
To analyse the spectral gap, it is standard to compare the variance of a test function against its energy or Dirichlet form on the NBC bases-ridge incidence graph.
However, an issue with this is that the function values induced on the ridges do not carry over through the induction.
They do not necessarily agree with the values in any $M|H$.
To overcome this, we prove a stronger \emph{variational Poincar\'e inequality} (\Cref{lem:variational-poincare}),
where the function on the ridges is assumed to be arbitrary.
By minimising the energy over this free function, we recover the standard Poincar\'e inequality.
This is proved in \Cref{sec:gap}.

In the induction, variance inside the blocks can be handled by the induction hypothesis, and the main difficulty is about the variance across different blocks.
Hyperplanes interact with each other through colines (flats of rank $r-2$).
A key inequality in the induction proof is the hyperplane-coline Poincar\'e inequality (\Cref{lem:hyperplane-coline}), proved in \Cref{sec:forms}.
This is a quadratic form over two functions $\varphi$ and $\psi$ on hyperplanes
and colines, respectively, where $\varphi$ is assumed to have mean $0$.
We prove it over deletion / contraction inductions.
While this form is lower bounded by the sum of its induced form over deletion and contraction (\Cref{lem:pf-phi-dc}),
the centring condition of $\varphi$ is not preserved.
To overcome this issue, we introduce an augmented form
\eqref{eq:pf-xi-def},\footnote{This augmented form was discovered by AI tools.
AI suggests that one can derive it by reverse-engineering the desired behaviours
of the form, and this form is the necessary solution.} that involves yet
another new function~$\omega$, and is easier to control through deletion and
contraction.

Lastly, in order to obtain the FPRAS, we cannot use the ordinary self-reduction
or annealing~\cite[Theorems~8 and~10]{ALO23}. Instead, we choose a fixed basis,
and delete the elements outside it one by one. At each step, we delete the
last element, so that the number of NBC bases decreases by a factor of at most
$r$, and the standard self-reduction applies. \Cref{thm:fpras} is proved in
\Cref{sec:counting}.

\setcounter{tocdepth}{0}
\section*{Acknowledgements}

We thank Jiaheng Wang for many useful discussions.

\section*{AI disclosure}

The initial proof was obtained via GPT-6 Astra Pro. We asked AI to generalise
our manuscript on paving matroids. An FPRAS for acyclic orientations was first
obtained, and then generalised to NBC bases.
The first proof relied heavily on combinatorial Hodge theory. We subsequently
worked together with AI to simplify the proof and make it elementary, resulting
in the proof we now present. In this process, and for the preparation of this
draft, we used Opus 5.5 and Gemini 4 Carbon and Neon.
\setcounter{tocdepth}{2}

\section{Preliminaries}\label{sec:prelim}

We recall the matroid notation and basic properties of NBC bases used
throughout. See~\cite{Oxl11} for standard matroid terminology. For a set $S$ and
an element $x$, let $S+x\defeq S\cup\{x\}$ and $S-x\defeq S\minus\{x\}$. For an
event $\mathsf A$, let $\mathbf{1}\{\mathsf A\}\in\{0,1\}$ denote its indicator.

Let $M$ be a matroid on ground set $E$. For any $T\subseteq E$, let $M\del
T$ and $M/T$ stand for the \emph{deletion} and the \emph{contraction} of $T$,
respectively. We also define the \emph{restriction} of $M$ to $T$ as $M|T=M\del
(E\minus T)$.

Let $r_M$ and $\cl_M$ denote the \emph{rank} and \emph{closure} operators of
$M$. We omit the subscript when the matroid is clear from context. A \emph{flat}
is a set $F\subseteq E$ with $\cl(F)=F$.

\begin{proposition}[{\cite[Propositions~3.1.6, 3.1.11 and 3.1.15]{Oxl11}}]
\label{prop:minors}
For a matroid $M$ on $E$, $T\subseteq E$, and $X\subseteq E\minus T$,
\begin{align*}
  r_{M\del T}(X)&=r_M(X),          & \cl_{M\del T}(X)&=\cl_M(X)\minus T;\\
  r_{M/T}(X)&=r_M(X\cup T)-r_M(T), & \cl_{M/T}(X)&=\cl_M(X\cup T)\minus T.
\end{align*}
In particular, $X$ is a flat of $M\del T$ if and only if $\cl_M(X) \subseteq
X\cup T$, while $X$ is a flat of $M/T$ if and only if $X\cup T$ is a flat of
$M$.
\end{proposition}

The flats $\mathcal{F}$ form a geometric lattice $\Lat(M) = (\mathcal{F}, \le)$
ordered by inclusion.

\begin{corollary}\label{cor:interval}
Let $A\le F$ be flats of a matroid $M$. Then $(M|F)/A$ is loopless, and
$X\mapsto X\cup A$ is an isomorphism from $\Lat((M|F)/A)$ onto the interval
$[A,F]$ of $\Lat(M)$, with inverse $Y\mapsto Y\minus A$.
\end{corollary}

\begin{proof}
First, notice that the flats of $M|F$ are exactly the flats of $M$ contained in
$F$. This follows from \Cref{prop:minors} with $T=E\minus F$: for $X\subseteq
F$, we get $\cl_{M|F}(X)=\cl_M(X)\cap F=\cl_M(X)$, since $\cl_M(X)\subseteq
\cl_M(F)=F$.

Next, by \Cref{prop:minors}, $\varnothing$ is a flat of $(M|F)/A$ because
$\varnothing\cup A=A$ is a flat of $M|F$ inherited from $M$. Thus, $(M|F)/A$
is loopless.

Finally, for the isomorphism, apply \Cref{prop:minors} to $M|F$ with $T=A$. A
set $X\subseteq F\minus A$ is a flat of $(M|F)/A$ if and only if $X\cup A$ is a
flat of $M|F$, that is, a flat of $M$ with $A\subseteq X\cup A\subseteq F$. This
gives the bijection, both directions of which preserve inclusion.
\end{proof}

A \emph{hyperplane} is a flat of rank $r(M)-1$, and a \emph{coline} is a flat
of rank $r(M)-2$. Let $\Hy(M)$ and $\Co(M)$ denote the sets of hyperplanes and
colines of $M$, respectively. For a coline $K\in\Co(M)$, let
\begin{align*}
  \Hy_K\defeq\{H\in\Hy(M):K<H\}
\end{align*}
be the set of hyperplanes containing $K$.
Applying the flat axiom (F3) of a matroid to $K$, whose covers in $\Lat(M)$ are the hyperplanes in $\Hy_K$, gives the following standard property~\cite[Section~1.4, Exercise~11]{Oxl11}.

\begin{lemma}\label{lem:coline-hyperplanes}
Let $M$ be a matroid of rank at least $2$, and let $K$ be a coline of $M$.
The sets $H\minus K$ for $H\in\Hy_K$ partition $E\minus K$.
In particular, for every $x\in E\minus K$, the flat $\cl(K+x)$ is the unique hyperplane in $\Hy_K$ containing $x$.
\end{lemma}

\subsection{NBC sets}

Let $\prec$ be a linear order on $E$.
Recall that a broken circuit is a set $Z-e$, where $Z$ is a circuit of $M$ and $e$ is its least element under $\prec$.
A subset of $E$ is \emph{NBC} if it contains no broken circuit, and an \emph{NBC basis} is a basis that is NBC.
Every NBC set is independent, since every circuit contains a broken circuit.
Let $\NBC_\prec(M)$ denote the set of NBC bases of $M$, and let $b_\prec(M)\defeq|\NBC_\prec(M)|$.
If $M$ has a loop $e$, then $\{e\}$ is a circuit and $\varnothing=\{e\}-e$ is a broken circuit, so $b_\prec(M)=0$.
In rank zero, a loopless matroid has $E=\varnothing$ and $\NBC_\prec(M)=\{\varnothing\}$, so $b_\prec(M)=1$.

A classic result is that the number of NBC bases does not depend on the ordering.

\begin{proposition}\label{prop:nbc-count}
Let $M$ be a loopless matroid.
Then, $b_\prec(M)$ is strictly positive and does not depend on the linear order
$\prec$ on $E$.
\end{proposition}

\begin{proof}
Bj\"orner~\cite[Proposition~7.4.5]{Bjo92} shows that $b_\prec(M)$ is determined by $\Lat(M)$ and its rank function, through its M\"obius function (see~\eqref{eq:pf-mobius} in \Cref{sec:pf-weights}, where we use this formula), so it does not depend on $\prec$.
Strict positivity holds because the broken-circuit complex of a loopless matroid contains the empty set and its facets are the NBC bases~\cite[Proposition~7.4.2(ii)]{Bjo92}.
\end{proof}

In view of \Cref{prop:nbc-count}, we drop the subscript $\prec$ from counts and let $b(M)\defeq b_\prec(M)$ (and $\NBC(M)\defeq\NBC_\prec(M)$ when the order is fixed).

The following proposition can be used as a membership test for NBC sets in
the implementation of the down-up walk. For $I\subseteq E$ and $x\in E$, let
$I_{\succ x}\defeq\{i\in I:i\succ x\}$.

\begin{proposition}\label{prop:nbc-suffix}
An independent set $I$ of $M$ is NBC if and only if
\begin{align}\label{eq:nbc-suffix}
  x\notin\cl(I_{\succ x})\qquad\text{for every }x\in E\minus I.
\end{align}
\end{proposition}

\begin{proof}
If $x\in E\minus I$ satisfies $x\in\cl(I_{\succ x})$, then since $I_{\succ x}$
is independent, $I_{\succ x}+x$ contains a circuit $Z$ through $x$. The least
element of $Z$ is $x$, so $Z-x\subseteq I$ is a broken circuit.
Conversely, if $I$ contains a broken circuit $Z-x$ where $x$ is the least
element of the circuit $Z$, then $x\notin I$ because $I$ is independent, and
$Z-x\subseteq I_{\succ x}$, giving $x\in\cl(I_{\succ x})$.
\end{proof}

For a basis $B$, condition~\eqref{eq:nbc-suffix} says that no $x\in E\minus
B$ is the least element of the unique circuit in $B+x$, that is, no element is
externally active with respect to $B$. Thus, for bases, \Cref{prop:nbc-suffix}
is the classical fact that the NBC bases are the bases of external activity zero
(see also~\cite[Proposition~3.1]{Bry77} and~\cite[Section~7.4]{Bjo92}).

The following equivalence is due to Bj\"orner~\cite[Lemma~3.7]{Bjo82} (see also
the proof of~\cite[Proposition~7.4.5]{Bjo92}).

\begin{proposition}\label{prop:flat-nbc}
Let $F$ be a flat of $M$ equipped with the induced order.
A subset $S\subseteq F$ is NBC in $M|F$ if and only if it is NBC in $M$.
\end{proposition}

\begin{proof}
The circuits of $M|F$ are the circuits of $M$ contained in $F$, so every broken
circuit of $M|F$ is a broken circuit of $M$.
Conversely, if $Z-e\subseteq S$ is a broken circuit of $M$ with least circuit
element $e$, then $e\in\cl(Z-e)\subseteq\cl(S)\subseteq F$, so $Z\subseteq F$ is
a circuit of $M|F$ and $Z-e$ is a broken circuit of $M|F$.
\end{proof}

A codimension-one NBC set can be extended in a canonical way.

\begin{proposition}\label{prop:extension}
Let $M$ be loopless of rank at least one, let $H\in\Hy(M)$, and let $I\in\NBC(M|H)$.
If $a$ is the least element of $E\minus H$, then $I+a\in\NBC(M)$.
\end{proposition}

\begin{proof}
Since $I$ is a basis of $M|H$ and $a\notin H=\cl(I)$, the set $I+a$ is a basis of $M$.
Suppose for contradiction that $I+a$ contains a broken circuit $C-e$, where $C$ is a circuit of $M$ with least element $e$.
Since $I$ is NBC in $M|H$ (and hence in $M$ by \Cref{prop:flat-nbc}), we cannot have $C-e\subseteq I$, so $a\in C-e$ and therefore $e\prec a$.
By the choice of $a$ as the least element of $E\minus H$, this forces $e\in H$.
Thus $C-a\subseteq I+e\subseteq H$, giving $a\in\cl(C-a)\subseteq H$, a contradiction.
\end{proof}

\Cref{prop:extension} leads to the following well-known greedy construction of
an NBC basis, which can serve as the initial state of the down-up walk.

\begin{corollary}\label{cor:greedy}
Let $M$ be loopless.
Scanning $E$ in increasing order and adding each element that keeps the current set independent produces an NBC basis.
\end{corollary}

\begin{proof}
Let $B=\{b_1\prec\dots\prec b_r\}$ be the basis produced by the greedy algorithm, and for $0\le k\le r$ let $I_k\defeq\{b_1,\dots,b_k\}$ and $F_k\defeq\cl(I_k)$.
For each $1\le k\le r$, the flat $F_{k-1}$ is a hyperplane of $M|F_k$.
Every element $x\in F_k$ with $x\prec b_k$ was inspected before $b_k$, so either $x\in I_{k-1}\subseteq F_{k-1}$ or $x$ was rejected as dependent on a subset of $I_{k-1}$, which again gives $x\in F_{k-1}$.
Thus $b_k$ is the least element of $F_k\minus F_{k-1}$.
Starting from $I_0=\varnothing\in\NBC(M|\varnothing)$ (as $M$ is loopless), applying \Cref{prop:extension} to $M|F_1,\dots,M|F_r=M$ yields $I_k\in\NBC(M|F_k)$ for all $0\le k\le r$, and in particular $B=I_r\in\NBC(M)$.
\end{proof}

\subsection{The least-element decomposition}

Our induction relies on decomposing $\NBC(M)$ into hyperplanes avoiding the least element.
The following is due to Bj\"orner~\cite[Proposition~3.8]{Bjo82}.

\begin{proposition}\label{prop:first-element}
Let $M$ be loopless of rank at least one, and let $z$ be the least element of $E$.
\begin{enumerate}[label=(\alph*)]
\item\label{it:first-in-every} Every $B\in\NBC(M)$ contains $z$.
\item\label{it:first-bijection} The map $B\mapsto B-z$ is a bijection from $\NBC(M)$ onto the disjoint union of the sets $\NBC(M|H)$ over the hyperplanes $H\in\Hy(M)$ with $z\notin H$, and its inverse is $I\mapsto I+z$.
In particular,
\begin{align*}
  b(M)=\sum_{H\in\Hy(M):\,z\notin H}b(M|H).
\end{align*}
\end{enumerate}
\end{proposition}

Bj\"orner~\cite[Proposition~3.8]{Bjo82} proves \Cref{prop:first-element} for simple matroids. 
Part~\ref{it:first-in-every} also appears in~\cite[Proposition~4.1]{Bry77} and in the proof of~\cite[Proposition~7.4.2(iii)]{Bjo92}.

The general loopless case reduces to the simple one.
If $y$ is parallel to an element $x\prec y$, then $\{x,y\}$ is a circuit with least element $x$, so $\{y\}$ is a broken circuit and $y$ lies in no NBC set.
Let $R$ be the set of least elements of the parallel classes of $M$, which contains $z$.
Then the NBC sets of $M$ are exactly the NBC sets of the simple matroid $M|R$~\cite[Proposition~7.4.1]{Bjo92}, and the same holds for $M|H$ and $(M|R)|(H\cap R)$ for every hyperplane $H$ of $M$.
Since $H\mapsto H\cap R$ is a bijection from the hyperplanes of $M$ onto those of $M|R$ that preserves whether $z$ is contained, \Cref{prop:first-element} for $M$ follows from the simple case applied to $M|R$.


\section{The spectral gap}\label{sec:gap}

In this section we prove \Cref{thm:gap}.
We start by recalling the Dirichlet form and the Poincar\'e inequality.
Let $P$ be the transition matrix of a Markov chain over a finite state space $\Omega$ with $|\Omega|\ge2$.
If $P$ is symmetric, then it is reversible with respect to the uniform distribution on $\Omega$.
Equip $\RR^\Omega$ with the inner product $\langle f,g\rangle=\sum_{x\in\Omega}f(x)g(x)$.
For $f:\Omega\to\RR$, let
\begin{align}\label{eqn:Dirichlet-Average-Var}
  \mathcal E_P^*(f,f)\defeq\langle f,(\Id-P)f\rangle,\qquad
  \overline f\defeq\frac1{|\Omega|}\sum_{x\in\Omega}f(x),\qquad
  \Var^*(f)\defeq\sum_{x\in\Omega}\bigl(f(x)-\overline f\bigr)^2
\end{align}
be the unnormalised Dirichlet form, the average, and the unnormalised variance of $f$,
where $\Id$ is the identity matrix.
Here we use the unnormalised versions (marked with a superscript $*$) to ease calculation later.
Let $\gap(P)\defeq1-\lambda_2(P)$, where $\lambda_2(P)$ is the second-largest eigenvalue of $P$, counted with multiplicity.
The following characterisation of the spectral gap is well-known:
\begin{align}\label{eq:poincare-gap}
  \gap(P)=\min_{f:\,\Var^*(f)\ne0}\frac{\mathcal E_P^*(f,f)}{\Var^*(f)}.
\end{align}
See for example~\cite[Remark~13.8]{LP17}.
Note that usually this is stated with respect to the normalised variance and Dirichlet form.
For uniform distributions, they are equivalent to the unnormalised ones.
In particular, if $\Var^*(f)\le C\,\mathcal E_P^*(f,f)$ for some $C>0$ and every $f:\Omega\to\RR$,
which is known as the Poincar\'e inequality,
then $\gap(P)\ge1/C$.

We repeatedly use the following identity for weighted averages, sometimes known as the bias–variance decomposition.
Let $x_1,\dots,x_m\in\RR$ have weights $w_1,\dots,w_m>0$, and let $W\defeq\sum_{i=1}^mw_i$ and $\overline x\defeq\frac1W\sum_{i=1}^mw_ix_i$.
Then, for every $c\in\RR$,
\begin{align}\label{eq:weighted-average}
  \sum_{i=1}^mw_i(x_i-c)^2=\sum_{i=1}^mw_i(x_i-\overline x)^2+W(\overline x-c)^2.
\end{align}
This follows by expanding $x_i-c=(x_i-\overline x)+(\overline x-c)$, since $\sum_{i=1}^mw_i(x_i-\overline x)=0$.

\subsection{Ridges and the facet--ridge incidence graph}\label{sec:ridges}

Let $M$ be an ordered loopless matroid of rank $r\ge1$.
Recall that the NBC sets of $M$ form the broken-circuit complex, a pure
simplicial complex whose facets are the NBC bases. A \emph{ridge} of $M$ is an
NBC set of size $r-1$, that is, a codimension-one face of the broken-circuit
complex. Let $\Ri(M)$ denote the set of ridges of $M$. Every ridge $I\in\Ri(M)$
is contained in a unique hyperplane, namely $H=\cl(I)\in\Hy(M)$. By
\Cref{prop:flat-nbc}, it satisfies $I\in\NBC(M|H)$, and, conversely, every
$I\in\NBC(M|H)$ for $H\in\Hy(M)$ is a ridge of $M$.
Thus
\begin{align}\label{eq:ridge-partition}
  \Ri(M)=\bigsqcup_{H\in\Hy(M)}\NBC(M|H).
\end{align}
For each ridge $I\in\Ri(M)$, let
\begin{align*}
  X_I\defeq\{a\in E\minus I:I+a\in\NBC(M)\}
\end{align*}
be its set of NBC extensions, which is nonempty by \Cref{prop:extension} applied to $H=\cl(I)$.

The \emph{facet--ridge incidence graph} $\Gamma_M$ is the bipartite graph with vertex set $\NBC(M)\sqcup\Ri(M)$, in which $B\in\NBC(M)$ and $I\in\Ri(M)$ are adjacent if $I\subseteq B$.
Its edges correspond bijectively to the pairs $(B,a)$ with $B\in\NBC(M)$ and $a\in B$, and to the pairs $(I,a)$ with $I\in\Ri(M)$ and $a\in X_I$, via
\begin{align}\label{eq:incidence-bijection}
  I=B-a,\qquad B=I+a.
\end{align}
In particular, every NBC basis has degree $r$ in $\Gamma_M$, and every ridge $I$ has degree $|X_I|$.

The down-up walk is the simple random walk on $\Gamma_M$ observed at even times.
Indeed, from $B\in\NBC(M)$, one step of the down-up walk moves to a uniformly random neighbour $I=B-a$ of $B$, and then to a uniformly random neighbour $I+x$ of $I$.
Hence, for distinct $B,B'\in\NBC(M)$, the walk can move from $B$ to $B'$ only through the ridge $I=B\cap B'$, which requires $|B\cap B'|=r-1$, and then $P_M(B,B')=1/(r|X_I|)$.
In particular, $P_M$ is symmetric, and therefore reversible with respect to the uniform distribution $\pi_M$.
Let $\mathcal E_{P_M}^*(f,f)$, $\overline f$, and $\Var^*(f)$ be as in \eqref{eqn:Dirichlet-Average-Var}, with $\Omega=\NBC(M)$.

For $f:\NBC(M)\to\RR$ and $g:\Ri(M)\to\RR$, we call $g$ a family of \emph{ridge values} and define the \emph{incidence energy}
\begin{align}\label{eq:incidence-energy}
  \mathcal E_M^*(f,g)\defeq\sum_{B\in\NBC(M)}\sum_{a\in B}\bigl(f(B)-g(B-a)\bigr)^2
  =\sum_{I\in\Ri(M)}\sum_{a\in X_I}\bigl(f(I+a)-g(I)\bigr)^2,
\end{align}
where the two sums agree by~\eqref{eq:incidence-bijection}.
Thus $\mathcal E_M^*(f,g)$ is the Dirichlet energy on $\Gamma_M$ of the function that equals $f$ on the NBC bases and $g$ on the ridges.
For $f:\NBC(M)\to\RR$, let $g^f:\Ri(M)\to\RR$ assign to each ridge the average of $f$ over its neighbours in $\Gamma_M$,
\begin{align*}
  g^f(I)\defeq\frac1{|X_I|}\sum_{a\in X_I}f(I+a)\qquad(I\in\Ri(M)).
\end{align*}
We use the same notation for restrictions $M|F$.

In the simplicial complex setting, the down-up walk is to go from level $r$ to level $r-1$ and then back up.
The function $g^f$ is indeed the one-step average of $f$ there, or the result of the down operator applied to $f$.
However we are not going to use this setting, and we refer interested readers to \cite{GM20}.

The incidence energy is in fact an upper bound of the Dirichlet form,
and can be thought of as a variational form of it.
Later, we will prove a variational Poincar\'e inequality using the incidence energy instead of the Dirichlet form.

\begin{lemma}\label{lem:dirichlet}
For every $f:\NBC(M)\to\RR$,
\begin{align}\label{eq:psd}
  \langle f,P_Mf\rangle=\frac1r\sum_{I\in\Ri(M)}\frac1{|X_I|}\left(\sum_{a\in X_I}f(I+a)\right)^2\ge0,
\end{align}
and for every $g:\Ri(M)\to\RR$,
\begin{align}\label{eq:energy-dirichlet}
  \mathcal E_M^*(f,g)=r\mathcal E_{P_M}^*(f,f)+\sum_{I\in\Ri(M)}|X_I|\bigl(g(I)-g^f(I)\bigr)^2.
\end{align}
In particular, $r\mathcal E_{P_M}^*(f,f)\le\mathcal E_M^*(f,g)$, with equality if and only if $g=g^f$.
\end{lemma}

\begin{proof}
  By definition of the walk, for any $B\in\NBC(M)$,
\begin{align*}
  (P_Mf)(B)=\frac1r\sum_{a\in B}\frac1{|X_{B-a}|}\sum_{x\in X_{B-a}}f(B-a+x).
\end{align*}
Multiplying by $f(B)$, summing over $B\in\NBC(M)$, and reindexing the pairs $(B,a)$ as $(I,a)$ via~\eqref{eq:incidence-bijection} gives
\begin{align*}
  \langle f,P_Mf\rangle=\frac1r\sum_{I\in\Ri(M)}\frac1{|X_I|}\sum_{a\in X_I}f(I+a)\sum_{x\in X_I}f(I+x),
\end{align*}
which is~\eqref{eq:psd}.
Likewise, since $|B|=r$ for every $B\in\NBC(M)$, reindexing gives
\begin{align*}
  \langle f,f\rangle=\frac1r\sum_{B\in\NBC(M)}\sum_{a\in B}f(B)^2=\frac1r\sum_{I\in\Ri(M)}\sum_{a\in X_I}f(I+a)^2.
\end{align*}
Subtracting~\eqref{eq:psd} and multiplying by $r$, we obtain
\begin{align*}
  r\mathcal E_{P_M}^*(f,f)
  &=\sum_{I\in\Ri(M)}\left[\sum_{a\in X_I}f(I+a)^2-\frac1{|X_I|}\left(\sum_{a\in X_I}f(I+a)\right)^2\right]\\
  &=\sum_{I\in\Ri(M)}\sum_{a\in X_I}\bigl(f(I+a)-g^f(I)\bigr)^2,
\end{align*}
where the second equality is~\eqref{eq:weighted-average} with $c=0$, applied for each ridge $I$ to the values $f(I+a)$ with $a\in X_I$ and unit weights, whose average is $g^f(I)$.
Applying~\eqref{eq:weighted-average} to the same values with $c=g(I)$ instead, summing over $I\in\Ri(M)$, and using~\eqref{eq:incidence-energy} proves~\eqref{eq:energy-dirichlet}.
The last statement follows since $|X_I|\ge1$ for every ridge $I$.
\end{proof}

In a typical local-to-global argument \cite{GM20,AL20}, the induction is carried out for $f$ and averages of $f$ only.
Here we do an induction on pairs $(f,g)$ with arbitrary ridge values $g$.
This flexibility is what makes the induction in the next section work: the ridge values that a hyperplane restriction $M|H$ inherits from $g$ are in general not the averages of the restriction of $f$, even when $g=g^f$.

\subsection{The variational Poincar\'e inequality}\label{sec:variational}

Our main estimate is the following Poincar\'e inequality for the incidence energy, which holds for arbitrary ridge values.

\begin{lemma}[Variational Poincar\'e inequality]\label{lem:variational-poincare}
Let $M$ be an ordered loopless matroid of rank $r\ge2$.
For every function $f:\NBC(M)\to\RR$ and every function $g:\Ri(M)\to\RR$,
\begin{align}\label{eqn:v-poincare}
  \Var^*(f)\le\binom r2\,\mathcal E_M^*(f,g).
\end{align}
\end{lemma}

By \Cref{lem:dirichlet}, the right-hand side of \eqref{eqn:v-poincare} is minimised at $g=g^f$, where it equals $\bigl(r^2(r-1)/2\bigr)\mathcal E_{P_M}^*(f,f)$.
Thus \Cref{lem:variational-poincare} implies a spectral gap bound via \eqref{eq:poincare-gap}.

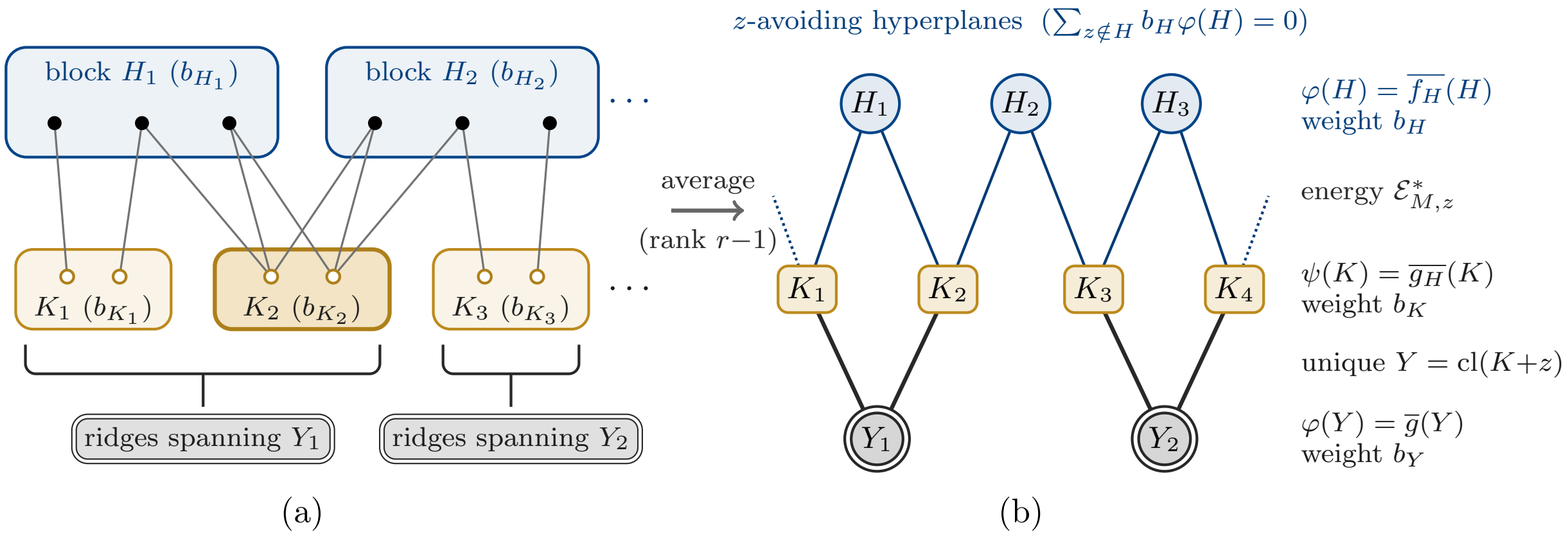
\begin{figure}[t]
\centering
\begin{tikzpicture}[
  every node/.style={font=\small},
  basis/.style={circle,fill=black,inner sep=1.45pt},
  kridge/.style={circle,draw=figochre!85!black,fill=white,thick,inner sep=1.35pt},
  hnode/.style={circle,draw=figblue,fill=figblue!11,thick,minimum size=0.60cm,inner sep=0pt,font=\footnotesize},
  knode/.style={rectangle,rounded corners=3pt,draw=figochre!92!black,fill=figochre!17,thick,minimum width=0.60cm,minimum height=0.48cm,inner sep=0pt,font=\footnotesize},
  ynode/.style={circle,draw=figcharcoal,double,double distance=1.1pt,fill=black!16,thick,minimum size=0.60cm,inner sep=0pt,font=\footnotesize}
]

\draw[fill=figblue!7,draw=figblue,thick,rounded corners=6pt] (0.05,2.45) rectangle (2.85,3.58);
\draw[fill=figblue!7,draw=figblue,thick,rounded corners=6pt] (3.35,2.45) rectangle (6.15,3.58);
\node[font=\normalsize,text=figblue!90!black] at (6.50,3.02) {$\cdots$};

\draw[fill=figochre!10,draw=figochre!92!black,thick,rounded corners=5pt] (0.15,0.68) rectangle (1.75,1.50);
\node[font=\scriptsize,text=black!90] at (0.95,0.88) {$K_1$ ($b_{K_1}$)};

\draw[fill=figochre!26,draw=figochre!85!black,very thick,rounded corners=5pt] (2.20,0.68) rectangle (4.00,1.50);
\node[font=\scriptsize,text=black!90] at (3.10,0.88) {$K_2$ ($b_{K_2}$)};

\draw[fill=figochre!10,draw=figochre!92!black,thick,rounded corners=5pt] (4.45,0.68) rectangle (6.05,1.50);
\node[font=\scriptsize,text=black!90] at (5.25,0.88) {$K_3$ ($b_{K_3}$)};
\node[font=\normalsize,text=black!90] at (6.50,1.09) {$\cdots$};

\node[fill=figblue!7,inner sep=1.5pt,font=\scriptsize,text=figblue!90!black] at (1.45,3.30) {block $H_1$ ($b_{H_1}$)};
\node[fill=figblue!7,inner sep=1.5pt,font=\scriptsize,text=figblue!90!black] at (4.75,3.30) {block $H_2$ ($b_{H_2}$)};

\draw[black!55,semithick] (0.55,2.80) -- (0.68,1.22);
\draw[black!55,semithick] (1.45,2.80) -- (1.22,1.22);
\draw[black!55,semithick] (1.45,2.80) -- (2.78,1.22);
\draw[black!55,semithick] (2.35,2.80) -- (2.78,1.22);
\draw[black!55,semithick] (2.35,2.80) -- (3.42,1.22);

\draw[black!55,semithick] (3.85,2.80) -- (2.78,1.22);
\draw[black!55,semithick] (3.85,2.80) -- (3.42,1.22);
\draw[black!55,semithick] (4.75,2.80) -- (3.42,1.22);
\draw[black!55,semithick] (4.75,2.80) -- (4.98,1.22);
\draw[black!55,semithick] (5.65,2.80) -- (5.52,1.22);

\foreach \x in {0.55,1.45,2.35,3.85,4.75,5.65} {
  \node[basis] at (\x,2.80) {};
}
\foreach \x in {0.68,1.22,2.78,3.42,4.98,5.52} {
  \node[kridge] at (\x,1.22) {};
}

\draw[figcharcoal,thick,rounded corners=3pt] (0.25,0.52) -- (0.25,0.22) -- (3.90,0.22) -- (3.90,0.52);
\draw[figcharcoal,thick] (2.08,0.22) -- (2.08,-0.12);
\node[draw=figcharcoal,double,double distance=0.9pt,fill=black!12,rounded corners=4pt,font=\scriptsize,text=black!90,inner sep=3pt] at (2.08,-0.45) {ridges spanning $Y_1$};

\draw[figcharcoal,thick,rounded corners=3pt] (4.55,0.52) -- (4.55,0.22) -- (5.95,0.22) -- (5.95,0.52);
\draw[figcharcoal,thick] (5.25,0.22) -- (5.25,-0.12);
\node[draw=figcharcoal,double,double distance=0.9pt,fill=black!12,rounded corners=4pt,font=\scriptsize,text=black!90,inner sep=3pt] at (5.25,-0.45) {ridges spanning $Y_2$};

\node at (3.10,-1.22) {(a)};

\draw[->,very thick,black!60] (6.90,1.90) -- (7.65,1.90);
\node[font=\scriptsize,text=black!85,above] at (7.28,1.94) {average};
\node[font=\scriptsize,text=black!85,below] at (7.28,1.86) {(rank $r{-}1$)};

\node[font=\scriptsize,text=figblue!90!black] at (10.50,3.82) {$z$-avoiding hyperplanes \;($\sum_{z\notin H} b_H\varphi(H)=0$)};

\draw[figblue!85!black,thick] (8.30,1.09) -- (8.95,3.00);
\draw[figblue!85!black,thick,densely dotted] (8.30,1.09) -- (7.95,2.05);
\draw[figblue!85!black,thick] (9.75,1.09) -- (8.95,3.00);
\draw[figblue!85!black,thick] (9.75,1.09) -- (10.50,3.00);
\draw[figblue!85!black,thick] (11.25,1.09) -- (10.50,3.00);
\draw[figblue!85!black,thick] (11.25,1.09) -- (12.05,3.00);
\draw[figblue!85!black,thick] (12.70,1.09) -- (12.05,3.00);
\draw[figblue!85!black,thick,densely dotted] (12.70,1.09) -- (13.05,2.05);

\draw[figcharcoal,very thick] (8.30,1.09) -- (9.02,-0.45);
\draw[figcharcoal,very thick] (9.75,1.09) -- (9.02,-0.45);
\draw[figcharcoal,very thick] (11.25,1.09) -- (11.98,-0.45);
\draw[figcharcoal,very thick] (12.70,1.09) -- (11.98,-0.45);

\node[hnode] at (8.95,3.00) {$H_1$};
\node[hnode] at (10.50,3.00) {$H_2$};
\node[hnode] at (12.05,3.00) {$H_3$};

\node[knode] at (8.30,1.09) {$K_1$};
\node[knode] at (9.75,1.09) {$K_2$};
\node[knode] at (11.25,1.09) {$K_3$};
\node[knode] at (12.70,1.09) {$K_4$};

\node[ynode] at (9.02,-0.45) {$Y_1$};
\node[ynode] at (11.98,-0.45) {$Y_2$};

\node[anchor=west,font=\scriptsize,text=figblue!90!black,align=left] at (13.25,3.00) {$\varphi(H)=\overline{f_H}(H)$\\[-1pt]weight $b_H$};
\node[anchor=west,font=\scriptsize,text=black!85] at (13.25,2.05) {energy $\mathcal E_{M,z}^*$};
\node[anchor=west,font=\scriptsize,text=black!90,align=left] at (13.25,1.09) {$\psi(K)=\overline{g_H}(K)$\\[-1pt]weight $b_K$};
\node[anchor=west,font=\scriptsize,text=black!90] at (13.25,0.32) {unique $Y=\cl(K{+}z)$};
\node[anchor=west,font=\scriptsize,text=black!90,align=left] at (13.25,-0.45) {$\varphi(Y)=\overline g(Y)$\\[-1pt]weight $b_Y$};

\node at (10.50,-1.22) {(b)};

\end{tikzpicture}
\caption{An illustration of the rank induction in
\Cref{lem:variational-poincare} and the hyperplane--coline graph of
\Cref{lem:hyperplane-coline}.
(a) Filled dots are the NBC bases (all contain $z$); hollow dots are the
$z$-containing ridges. Solid edges join $B=z+I$ to $B-a$, $a\in I$. These NBC
sets $S$ are partitioned according to the $z$-avoiding flat $F=\cl(S-z)$ they
map to; the sets mapping to a given $F$ form the block of $F$, namely $\{z + I
: I \in \NBC(M|F)\}$, of size $b_F$. NBC bases map to $z$-avoiding hyperplanes
$H$ (blue), and $z$-containing ridges map to $z$-avoiding colines $K$ (ochre).
In turn, the $K$-blocks are partitioned by the $z$-containing hyperplane
$Y=\cl(K+z)$ they map to (dark brackets). Note that distinct $H$-blocks may
share the same coline ridges (such as $K_2$ above), so $g_H$ inherits common
ridge values across blocks.
(b)~Applying the rank-$(r{-}1)$ induction hypothesis within each
block compresses the picture to the three-tier incidence graph of the
hyperplane--coline lemma: each $z$-avoiding coline $K$ connects upward to
the $z$-avoiding hyperplanes in $\Hy_K$ (producing $\mathcal E_{M,z}^*$)
and downward to the unique $z$-containing hyperplane $Y=\cl(K+z)$ (producing
disjoint stars whose averages are $\overline g(Y)$).}
\label{fig:induction}
\end{figure}

We prove \Cref{lem:variational-poincare} by induction on the rank. 
Let $z$ be the least element of $E$.
We decompose $\NBC(M)$ according to the least element decomposition, \Cref{prop:first-element}.
We call a flat of $M$ \emph{$z$-avoiding} if it does not contain $z$, and \emph{$z$-containing} otherwise.
For a $z$-avoiding hyperplane $H$, the \emph{block} of $H$ is the set $\{z+I:I\in\NBC(M|H)\}$.
By \Cref{prop:first-element}\ref{it:first-bijection}, the blocks of the $z$-avoiding hyperplanes partition $\NBC(M)$.
\Cref{fig:induction} illustrates this block decomposition, the shared coline ridges, and the resulting hyperplane--coline incidence graph of \Cref{lem:hyperplane-coline}.

For the inductive step, a typical choice is to decompose the variance.
Here the decomposition is over the blocks.
In the rest of this section, for a flat $F$ of $M$, let $b_F\defeq b(M|F)$.
As $(M|G)|F=M|F$ for flats $F\le G$, the count $b_F$ is the same in $M$ and in every restriction $M|G$ with $G\ge F$.
For a flat $F$ of $M$ and a function $h$ whose domain contains $\NBC(M|F)$, let
\begin{align}\label{eq:flat-average}
  \overline h(F)\defeq\frac1{b_F}\sum_{I\in\NBC(M|F)}h(I)
\end{align}
be the average of $h$ over the NBC bases of $M|F$. 
Thus $\overline f(E)=\overline f$ for $f:\NBC(M)\to\RR$.
Assume without loss of generality that $\overline f=0$.
For each $z$-avoiding hyperplane $H$, define $f_H:\NBC(M|H)\to\RR$ by
\begin{align}\label{eqn:f_H}
  f_H(I)\defeq f(z+I)\qquad(I\in\NBC(M|H)).
\end{align}
By~\eqref{eq:flat-average}, $\overline{f_H}(H)$ is the average of $f$ on the block of $H$.
Since the blocks partition $\NBC(M)$, we have $\sum_{H:\,z\notin H}b_H\overline{f_H}(H)=\sum_{B\in\NBC(M)}f(B)=0$.
By the law of total variance we have
\begin{align}\label{eq:nbc-incidence-block-centering}
  \Var^*(f)=\sum_{H:\,z\notin H}\Var^*(f_H)+\sum_{H:\,z\notin H}b_H\overline{f_H}(H)^2.
\end{align}
The term $\Var^*(f_H)$ can be handled via the induction hypothesis.
The main difficulty is to handle $b_H\overline{f_H}(H)^2$, which is essentially the variance between blocks.

The blocks interact with each other through the colines.
The next lemma is a key inequality to our proof.

\begin{lemma}[Hyperplane--coline Poincar\'e inequality]\label{lem:hyperplane-coline}
Let $M$ be a loopless matroid of rank at least two and let $z\in E$.
Let $\varphi$ be a function on the hyperplanes of $M$ with $\sum_{H\in\Hy(M):\,z\notin H}b_H\varphi(H)=0$, and let $\psi$ be a function on the $z$-avoiding colines of $M$.
Then
\begin{align}\label{eq:hyperplane-coline}
  \sum_{H\in\Hy(M):\,z\notin H}b_H\varphi(H)^2+\sum_{K\in\Co(M):\,z\notin K}b_K\psi(K)^2 
  &\quad\le\sum_{K\in\Co(M):\,z\notin K}b_K\sum_{H\in\Hy_K}(\varphi(H)-\psi(K))^2.
\end{align}
\end{lemma}

If we consider the incidence graph between the hyperplanes and $z$-avoiding colines,
the RHS of \eqref{eq:hyperplane-coline} is the weighted incidence energy,
whereas the LHS are the second moment except that $z$-containing hyperplanes contribute $0$.
This is why we call it a Poincar\'e-type inequality.

In the proof below, $\varphi(H)$ is the average of $f$ on the block of $H$ when $z\notin H$, and the average of $g$ over the ridges spanning $H$ when $z\in H$.
Moreover, $\psi(K)$ is the average of $g$ over the ridges $z+J$ with $J\in\NBC(M|K)$.
We prove \Cref{lem:hyperplane-coline} in \Cref{sec:forms}.

\begin{proof}[Proof of \Cref{lem:variational-poincare}]
Subtracting a constant from $f$ and from every ridge value $g(I)$ changes neither $\Var^*(f)$ nor $\mathcal E_M^*(f,g)$, so it suffices to prove \Cref{lem:variational-poincare} when $\overline f=0$.
We prove \eqref{eqn:v-poincare} by an induction on $r\ge 1$.
However, it is hard to carry out the induction with \eqref{eqn:v-poincare} alone,
because we also need some control on $g$.
We enhance the induction hypothesis to prove in addition
\begin{align}
  \sum_{H\in\Hy(M)}b_H\overline g(H)^2&\le r\,\mathcal E_M^*(f,g),\label{eq:nbc-average-bound}
\end{align}
where, for each $H\in\Hy(M)$, $\overline g(H)$ is given by~\eqref{eq:flat-average} and is the \emph{ridge average} of $g$ on $H$, that is, the average of $g$ over the ridges spanning $H$ (see~\eqref{eq:ridge-partition}).


\smallskip
\noindent\emph{Base case ($r=1$).}
In rank one, the least element forms the unique NBC basis $B$, and the empty flat $\varnothing$ is the unique hyperplane, with $b_\varnothing=1$ and $\overline g(\varnothing)=g(\varnothing)$.
Since $\overline f=0$, we have $f(B)=0$ and $\Var^*(f)=0$, which gives~\eqref{eqn:v-poincare}, and $\mathcal E_M^*(f,g)=g(\varnothing)^2=b_\varnothing\overline g(\varnothing)^2$, which gives~\eqref{eq:nbc-average-bound}.

\smallskip
\noindent\emph{Induction step ($r\ge2$).}
Let $M$ have rank $r$, assume~\eqref{eqn:v-poincare} and~\eqref{eq:nbc-average-bound} hold in rank $r-1$, and let $z$ be the least element of $E$.

We are going to apply the induction hypothesis on $M|H$ where $H$ is a $z$-avoiding hyperplane.
The restrictions $M|H$ inherit ridge values from $g$ as follows.
For each $z$-avoiding hyperplane $H$, define $g_H:\Ri(M|H)\to\RR$ by $g_H(J)\defeq g(z+J)$, in the same way as $f_H$ in~\eqref{eqn:f_H}.
This is valid because $z+J$ must be a ridge of $M$ by \Cref{prop:nbc-suffix}.
Unlike the domains of the functions $f_H$, the domains of the functions $g_H$ overlap: a ridge $J$ of $M|H$ is also a ridge of $M|H'$ for every $z$-avoiding hyperplane $H'>\cl(J)$, and $g_H(J)=g_{H'}(J)$.
Let
\begin{align*}
  S\defeq\sum_{H:\,z\notin H}\mathcal E_{M|H}^*(f_H,g_H).
\end{align*}


We decompose $\Var^*(f)$ as in \eqref{eq:nbc-incidence-block-centering}, and
together with the induction hypothesis of \eqref{eqn:v-poincare} on each $M|H$
with $f_H$ and $g_H$,
\begin{align*}
  \Var^*(f)
  =\sum_{H:\,z\notin H}\Var^*(f_H)+\sum_{H:\,z\notin H}b_H\overline{f_H}(H)^2
  \le\binom{r-1}2S+\sum_{H:\,z\notin H}b_H\overline{f_H}(H)^2.
\end{align*}
We claim that
\begin{align}\label{eqn:phi-S}
  \sum_{H:\,z\notin H}b_H\overline{f_H}(H)^2 \le (r-1)S,
\end{align}
and
\begin{align}  \label{eqn:S-energy}
  S\le \mathcal E_M^*(f,g),
\end{align}
which would finish the induction step for \eqref{eqn:v-poincare}.

For~\eqref{eqn:S-energy}, we decompose $\mathcal E_M^*(f,g)$ similar to how we decompose the variance:
\begin{align}
  \mathcal E_M^*(f,g)
  &=\sum_{B\in\NBC(M)}\sum_{a\in B}\bigl(f(B)-g(B-a)\bigr)^2\notag\\
  &=\sum_{H:\,z\notin H}\ \sum_{I\in\NBC(M|H)}\ \sum_{a\in z+I}\bigl(f(z+I)-g(z+I-a)\bigr)^2\notag\\
  &=\sum_{H:\,z\notin H}\ \sum_{I\in\NBC(M|H)}\left[\bigl(f(z+I)-g(I)\bigr)^2+\sum_{a\in I}\bigl(f(z+I)-g(z+(I-a))\bigr)^2\right]\notag\\
  &=\sum_{H:\,z\notin H}\ \sum_{I\in\NBC(M|H)}\left[\bigl(f_H(I)-g(I)\bigr)^2+\sum_{a\in I}\bigl(f_H(I)-g_H(I-a)\bigr)^2\right]\notag\\
  &=\sum_{H:\,z\notin H}\ \sum_{I\in\NBC(M|H)}\bigl(f_H(I)-g(I)\bigr)^2+\sum_{H:\,z\notin H}\mathcal E_{M|H}^*(f_H,g_H)\notag\\
  &=\sum_{H:\,z\notin H}\ \sum_{I\in\NBC(M|H)}\bigl(f_H(I)-g(I)\bigr)^2+S,\label{eq:nbc-incidence-split}
\end{align}
where we used the least element decomposition (\Cref{prop:first-element}\ref{it:first-bijection}) in the second equality,
and the definitions of $f_H$ and $g_H$.
The first sum in~\eqref{eq:nbc-incidence-split} is nonnegative, which proves~\eqref{eqn:S-energy}.

For~\eqref{eqn:phi-S}, we prove the stronger bound
\begin{align}\label{eq:nbc-key}
  \sum_{H:\,z\notin H}b_H\overline{f_H}(H)^2+\sum_{Y:\,z\in Y}b_Y\overline g(Y)^2\le(r-1)S,
\end{align}
where $H$ and $Y$ both denote hyperplanes.
It will also be useful for~\eqref{eq:nbc-average-bound}.

To prove \eqref{eq:nbc-key}, first fix a $z$-avoiding hyperplane $H$.
In $M|H$, the hyperplanes are the colines $K<H$ of $M$, and $(M|H)|K=M|K$ for each of them.
The ridge average $\overline{g_H}(K)$ of $g_H$ on $K$ depends only on $K$.
Recall that $g_H(J) = g(z+J)$.
Apply the second induction hypothesis~\eqref{eq:nbc-average-bound} to $M|H$ with the functions $f_H-\overline{f_H}(H)$ and $g_H-\overline{f_H}(H)$.
We have
\begin{align*}
  \sum_{K<H}b_K\bigl(\overline{g_H}(K)-\overline{f_H}(H)\bigr)^2\le(r-1)\,\mathcal E_{M|H}^*(f_H,g_H).
\end{align*}
Summing over the $z$-avoiding hyperplanes $H$ gives
\begin{align}\label{eq:nbc-children-sum}
  \mathcal E_{M,z}^*\le(r-1)S,
\end{align}
where
\begin{align*}
  \mathcal E_{M,z}^*\defeq\sum_{H:\,z\notin H}\sum_{K<H}b_K\bigl(\overline{f_H}(H)-\overline{g_H}(K)\bigr)^2.
\end{align*}
This is the energy for the incidence graph between $z$-avoiding hyperplanes and $z$-avoiding colines.

Thus, to show \eqref{eq:nbc-key}, we still need to show
\begin{align}\label{eq:nbc-key-energy}
  \sum_{H:\,z\notin H}b_H\overline{f_H}(H)^2+\sum_{Y:\,z\in Y}b_Y\overline g(Y)^2\le\mathcal E_{M,z}^*.
\end{align}
We prove~\eqref{eq:nbc-key-energy} with \Cref{lem:hyperplane-coline}.
For a $z$-avoiding coline $K$, let $\psi(K)$ be the average of $g(z+J)$ over $J\in\NBC(M|K)$, so that $\psi(K)=\overline{g_H}(K)$ for every $z$-avoiding hyperplane $H>K$.
For a $z$-containing hyperplane $Y$, \Cref{prop:first-element}\ref{it:first-bijection} applied to $M|Y$ partitions $\NBC(M|Y)$ into the sets $\{z+J:J\in\NBC(M|K)\}$ over the $z$-avoiding colines $K<Y$.
Hence the weights $b_K$ of these colines sum to $b_Y$, and the ridge average of $g$ on $Y$ satisfies
\begin{align}\label{eq:nbc-containing-averages}
  \overline g(Y)=\frac1{b_Y}\sum_{K<Y:\,z\notin K}b_K\psi(K).
\end{align}
Let $\varphi(H)\defeq\overline{f_H}(H)$ for every $z$-avoiding hyperplane $H$ and $\varphi(Y)\defeq\overline g(Y)$ for every $z$-containing hyperplane $Y$, and apply \Cref{lem:hyperplane-coline} to $\varphi$ and $\psi$.
The centring condition of \Cref{lem:hyperplane-coline} holds because the blocks partition $\NBC(M)$ and $\overline f=0$.
Recall from \Cref{lem:coline-hyperplanes} that for a $z$-avoiding coline $K$, the hyperplane $\cl(K+z)$ is the unique member of $\Hy_K$ that contains $z$, and the other members of $\Hy_K$ avoid $z$.
The right-hand side of~\eqref{eq:hyperplane-coline} then expands as
\begin{align}
  &\sum_{K:\,z\notin K}b_K\sum_{H\in\Hy_K}\bigl(\varphi(H)-\psi(K)\bigr)^2\notag\\
  &\quad=\sum_{K:\,z\notin K}b_K\left[\sum_{H\in\Hy_K:\,z\notin H}\bigl(\varphi(H)-\psi(K)\bigr)^2+\bigl(\varphi(\cl(K+z))-\psi(K)\bigr)^2\right]\notag\\
  &\quad=\sum_{H:\,z\notin H}\ \sum_{K<H}b_K\bigl(\varphi(H)-\psi(K)\bigr)^2+\sum_{Y:\,z\in Y}\ \sum_{K<Y:\,z\notin K}b_K\bigl(\overline g(Y)-\psi(K)\bigr)^2\notag\\
  &\quad=\mathcal E_{M,z}^*+\sum_{Y:\,z\in Y}\left[\sum_{K<Y:\,z\notin K}b_K\psi(K)^2-b_Y\overline g(Y)^2\right]\notag\\
  &\quad=\mathcal E_{M,z}^*+\sum_{K:\,z\notin K}b_K\psi(K)^2-\sum_{Y:\,z\in Y}b_Y\overline g(Y)^2,\label{eq:nbc-rhs-expansion}
\end{align}
where the third equality uses the definitions of $\varphi$, $\psi$ and $\mathcal E_{M,z}^*$ in the first sum, and~\eqref{eq:weighted-average} with $c=0$ in the second sum, applied for each $z$-containing $Y$ to the values $\psi(K)$ at the $z$-avoiding colines $K<Y$ with weights $b_K$, which sum to $b_Y$ and have weighted average $\overline g(Y)$ by~\eqref{eq:nbc-containing-averages},
and the last holds because every $z$-avoiding coline lies below exactly one $z$-containing hyperplane.
Substituting~\eqref{eq:nbc-rhs-expansion} into~\eqref{eq:hyperplane-coline}, the sums $\sum_{K:\,z\notin K}b_K\psi(K)^2$ on the two sides cancel, and what remains is~\eqref{eq:nbc-key-energy}.
Together with~\eqref{eq:nbc-children-sum}, this proves~\eqref{eq:nbc-key}, and hence~\eqref{eqn:phi-S} and \Cref{eqn:v-poincare}.

What remains is the inductive step for \eqref{eq:nbc-average-bound}.
Here we also use the deletions of $z$.
For each $z$-avoiding hyperplane $H$, the values $f_H(I)-g(I)$ at $I\in\NBC(M|H)$ have average $\overline{f_H}(H)-\overline g(H)$ by~\eqref{eq:flat-average}.
Applying~\eqref{eq:weighted-average} to these values with unit weights and $c=0$, and dropping the first sum on its right-hand side, which is nonnegative, gives
\begin{align}\label{eq:nbc-block-average-error}
  \sum_{I\in\NBC(M|H)}\bigl(f_H(I)-g(I)\bigr)^2\ge b_H\bigl(\overline{f_H}(H)-\overline g(H)\bigr)^2.
\end{align}
Substituting~\eqref{eq:nbc-block-average-error} and~\eqref{eq:nbc-key} into~\eqref{eq:nbc-incidence-split} gives
\begin{align*}
  \mathcal E_M^*(f,g)
  &\ge\sum_{H:\,z\notin H}b_H\bigl(\overline{f_H}(H)-\overline g(H)\bigr)^2+S\\
  &\ge\sum_{H:\,z\notin H}b_H\left[\bigl(\overline{f_H}(H)-\overline g(H)\bigr)^2+\frac{\overline{f_H}(H)^2}{r-1}\right]+\frac1{r-1}\sum_{Y:\,z\in Y}b_Y\overline g(Y)^2.
\end{align*}
For each $z$-avoiding hyperplane $H$,
\begin{align*}
  \bigl(\overline{f_H}(H)-\overline g(H)\bigr)^2+\frac{\overline{f_H}(H)^2}{r-1}
  =\frac r{r-1}\left(\overline{f_H}(H)-\frac{r-1}r\,\overline g(H)\right)^2+\frac{\overline g(H)^2}r
  \ge\frac{\overline g(H)^2}r.
\end{align*}
Since also $1/(r-1)\ge1/r$, it follows that
\begin{align*}
  \mathcal E_M^*(f,g)\ge\frac1r\sum_{H:\,z\notin H}b_H\overline g(H)^2+\frac1r\sum_{Y:\,z\in Y}b_Y\overline g(Y)^2=\frac1r\sum_{H\in\Hy(M)}b_H\overline g(H)^2,
\end{align*}
which is~\eqref{eq:nbc-average-bound}, finishing the induction and the proof of
\Cref{lem:variational-poincare}.
\end{proof}

\begin{remark}\label{rem:sharper-constant}
  One may notice that the argument above is lossy.
  Indeed the same argument can give a better bound than $\binom r2$ in \Cref{lem:variational-poincare}, at the cost of a less transparent proof.
Instead of proving~\eqref{eqn:v-poincare} and~\eqref{eq:nbc-average-bound} separately, one can prove by induction on $k\le r$ the single inequality
\begin{align*}
  \lambda\Var^*(f)+\eta_k\sum_{H\in\Hy(M)}b_H\overline g(H)^2\le\mathcal E_M^*(f,g)
\end{align*}
for every ordered loopless matroid $M$ of rank $k$, every $f$ with $\overline f=0$, and every $g$, where $\eta_1\defeq1$ and $\eta_k\defeq(\eta_{k-1}-\lambda)/(1+\eta_{k-1}-\lambda)$ for $2\le k\le r$.
This makes the argument resemble \cite{GM20} more.
The choice $\lambda=4\sin^2\frac{\pi}{4r-2}$ makes $\eta_r=0$, which gives~\eqref{eqn:v-poincare} with $\binom r2$ replaced by $1/\lambda$, and hence $\gap(P_M)\ge\lambda/r$.
The ratio of the two bounds tends to $\pi^2/8$ as $r\to\infty$.
We present the version with two separate induction hypotheses because its proof is cleaner.
\end{remark}

\subsection{Proof of \texorpdfstring{\Cref{thm:gap}}{Theorem 1.1}}\label{sec:proof-gap}

We now deduce \Cref{thm:gap} from \Cref{lem:variational-poincare}.


\begin{proof}[Proof of \Cref{thm:gap}]
Symmetry of $P_M$ gives reversibility with respect to $\pi_M$, and~\eqref{eq:psd} shows that $P_M$ is positive semidefinite.
If $r=0$, the empty set is the unique basis.
If $r=1$, the least element of $E$ forms the unique NBC basis by \Cref{prop:first-element}\ref{it:first-in-every}.
Whenever $r\le1$ or $b(M)=1$, the state space is a singleton and the chain is at stationarity.

Suppose now that $r\ge2$ and $b(M)\ge2$.
Plugging $g=g^f$ in \Cref{lem:variational-poincare} recovers the standard Poincar\'e inequality by \eqref{eq:energy-dirichlet} with constant $\frac{r^2(r-1)}{2}=\frac{1}{\gamma}$.
Then \eqref{eqn:spectral-gap} follows from symmetry of $P_M$ and \eqref{eq:poincare-gap}.
It also implies that $P_M$ is irreducible.
By~\eqref{eq:psd}, all eigenvalues of $P_M$ are nonnegative, so the absolute spectral gap of $P_M$ equals $\gap(P_M)$, and the relaxation time of $P_M$ (see~\cite[Section~12.2]{LP17}) is at most $1/\gamma$.
By \Cref{prop:first-element}\ref{it:first-in-every}, every NBC basis contains the least element of $E$, so $b(M)\le\binom{n-1}{r-1}$, and the least stationary probability is $1/b(M)\ge\binom{n-1}{r-1}^{-1}$.
Hence~\cite[Theorem~12.4]{LP17} gives~\eqref{eqn:tmix}.

Finally, \Cref{cor:greedy} finds an initial NBC basis using $n$ independence-oracle calls.
To implement one step of the down-up walk from $B$, delete a uniform $a\in B$,
set $I\defeq B-a$, and test each $x\in E\minus I$ as follows: one oracle call
checks whether $B'\defeq I+x$ is independent, and if so, \Cref{prop:nbc-suffix}
checks whether $B'\in\NBC(M)$ using one independence call to $B'_{\succ e}+e$
for each $e\in E\minus B'$.
This lists $X_I$ using at most $(n-r+1)+(n-r+1)(n-r)=(n-r+1)^2$ oracle calls.
\end{proof}

\subsection{Counting NBC bases}\label{sec:counting}

Now we prove \Cref{thm:fpras} by the standard self-reduction \cite{JVV86}, which repeatedly deletes the last element.
The following deletion--contraction properties follow from Brylawski~\cite[Proposition~3.2]{Bry77} and \Cref{prop:nbc-count}.

\begin{proposition}\label{prop:last-element}
Let $M$ be a loopless matroid of rank at least one, let $q\in E(M)$, and equip $E(M)-q$ with the induced order.
\begin{enumerate}[label=(\alph*)]
\item\label{it:last-avoid} If $q$ is the last element of $E(M)$, then the NBC sets of $M$ avoiding $q$ are the NBC sets of $M\del q$.
In particular, if $q$ is not a coloop of $M$, then $\{B\in\NBC(M):q\notin B\}=\NBC(M\del q)$.
\item\label{it:last-dc} We have $b(M)=b(M/q)$ if $q$ is a coloop of $M$, and $b(M)=b(M\del q)+b(M/q)$ if $\{q\}$ is a flat and $q$ is not a coloop of $M$.
\end{enumerate}
\end{proposition}

After deleting the last element, the number of NBC bases decreases by a factor $r$ at most.
\begin{lemma}\label{lem:deletion-ratio}
Let $M$ be a loopless matroid of rank $r\ge2$, let $q\in E(M)$ be an element that is not a coloop, and let $M'\defeq M\del q$.
Then
\begin{align}\label{eq:deletion-ratio}
  \frac{b(M')}{b(M)}\ge\frac1r.
\end{align}
\end{lemma}

\begin{proof}
Since $b(M)$ and $b(M')$ do not depend on the order by \Cref{prop:nbc-count}, we may assume that $q$ is last.
Then $\{B\in\NBC(M):q\notin B\}=\NBC(M')$ by \Cref{prop:last-element}\ref{it:last-avoid}.
Thus exactly $b(M')$ NBC bases of $M$ avoid $q$, and it suffices to show that at most $(r-1)b(M')$ NBC bases of $M$ contain $q$.
We map each NBC basis containing $q$ to an NBC basis of $M'$, and show that at most $r-1$ of them map to each NBC basis of $M'$.

Let $B\in\NBC(M)$ such that $q\in B$.
The set $I\defeq B-q$ is an NBC set of $M'$ by \Cref{prop:last-element}\ref{it:last-avoid}.
Since $|I|=r-1$ and $r(M')=r$, the set $I$ spans a hyperplane $H\defeq\cl_{M'}(I)$ of $M'$ with $I\in\NBC(M'|H)$ by \Cref{prop:flat-nbc}.
Let $x$ be the least element of $E(M')\minus H$.
Then \Cref{prop:extension} applied to $M'$ gives $B'\defeq I+x\in\NBC(M')$, and we map $B$ to $B'$.

Let $a$ be the least element of $E(M)$.
Since $|E(M)|\ge r\ge2$ and $q$ is last, $a\ne q$, and $a\in B$ by \Cref{prop:first-element}\ref{it:first-in-every}.
Thus $a\in I$, while $x\notin H\supseteq I$, so $x\in B'-a$.
Since $B=B'-x+q$, the basis $B$ is determined by $B'$ and the element $x\in B'-a$, so at most $|B'-a|=r-1$ bases $B$ map to each $B'\in\NBC(M')$.
Hence $b(M)\le b(M')+(r-1)b(M')=rb(M')$, which is~\eqref{eq:deletion-ratio}.
\end{proof}

Then we use the down-up walk to estimate the product of these ratios.

\begin{proof}[Proof of \Cref{thm:fpras}]
Given a matroid $M$ on $n$ elements via an independence oracle, we first handle the degenerate cases using $O(n)$ oracle calls.
Test each singleton $\{e\}$ for independence, and return $0$ if a loop is found.
Otherwise $M$ is loopless, and we run the greedy algorithm to find a basis $B_0$ and its size $r=r(M)$.
If $r\le1$ or $r=n$, then $b(M)=1$ and we return $1$.

Assume now that $M$ is loopless with $2\le r<n$.
Enumerate $E\minus B_0$ as $q_0,\dots,q_{n-r-1}$, and define the deletion sequence
\begin{align*}
  M_0\defeq M,\qquad M_{i+1}\defeq M_i\minus q_i,\qquad a_i\defeq\frac{b(M_{i+1})}{b(M_i)}\qquad(0\le i<n-r).
\end{align*}
Each $M_i$ is loopless of rank $r$, as it contains the basis $B_0$.
Hence $q_i\notin B_0$ is not a coloop of $M_i$, and $M_{n-r}$ is the free matroid on $B_0$, with $b(M_{n-r})=1$.
At stage $i$, choose a linear order on $E(M_i)$ that places all elements of $B_0$ first and $q_i$ last.
Then the greedy algorithm on $M_i$ returns $B_0$, so $B_0\in\NBC(M_i)$ by \Cref{cor:greedy}.
Let $\pi_i$ be the uniform distribution on $\NBC(M_i)$.
Since $b(M_i)$ and $b(M_{i+1})$ do not depend on the order by \Cref{prop:nbc-count}, \Cref{prop:last-element}\ref{it:last-avoid} and \Cref{lem:deletion-ratio} applied to $M_i$ and $q_i$ give, for $B_i\sim\pi_i$,
\begin{align}\label{eq:counting-ratios}
  a_i=\Pr[q_i\notin B_i]\ge\frac1r,\qquad
  b(M)=\frac{b(M_0)}{b(M_{n-r})}=\prod_{i=0}^{n-r-1}a_i^{-1}.
\end{align}
Each independence query to $M_i$ is an independence query to $M$ on the same subset.
By \Cref{thm:gap} applied to $M_i$ starting from $B_0$, for every $\zeta\in(0,1)$ we can sample from $\NBC(M_i)$ within total variation distance $\zeta$ of $\pi_i$ using $O\bigl(r^3(n+\log(1/\zeta))\bigr)$ steps of the down-up walk, each taking at most $n^2$ oracle calls (and $O(n^2)$ elementary operations by scanning $E(M_i)$ in decreasing order to maintain $B'_{\succ e}$).

With $O\bigl(r(n-r)\eps^{-2}\bigr)$ independent samples per stage at tolerance $\zeta=\Theta\bigl(\frac{\eps}{r(n-r)}\bigr)$, the standard telescoping-product estimator~\cite{JVV86} (see~\cite[Section~3.2]{Jer03}) estimates $b(M)$ via~\eqref{eq:counting-ratios} within relative error $\eps$ with probability at least $3/4$.
Since $n-r\le n$ and $\log(1/\zeta)=O(\log n+\log(1/\eps))$, each stage takes time $O\bigl(r^4 n^3(n+\log(1/\eps))\eps^{-2}\bigr)$ (counting each oracle call as unit time).
Across all $n-r$ stages, taking the median of $O(\log(1/\delta))$ independent runs boosts the success probability to at least $1-\delta$ in total time $O\bigl(r^4 n^4(n+\log(1/\eps))\eps^{-2}\log(1/\delta)\bigr)$.
\end{proof}

\section{Proof of the hyperplane--coline Poincar\'e inequality}\label{sec:forms}

Throughout this section, $M$ is a loopless matroid and $z\in E$.
As in \Cref{sec:variational}, a flat of $M$ is $z$-avoiding if it does not contain $z$, and $z$-containing otherwise.
For a function $\varphi$ on $\Hy(M)$, a function $\psi$ on the $z$-avoiding colines of $M$, and a $z$-avoiding coline $K$, let
\begin{align}\label{eq:pf-Phi-def}
  B_K(\varphi,\psi)&\defeq\sum_{H\in\Hy_K}\bigl(\varphi(H)-\psi(K)\bigr)^2-\psi(K)^2,\notag\\
  \Phi_z^M(\varphi,\psi)&\defeq\sum_{K\in\Co(M):\,z\notin K}b(M|K)B_K(\varphi,\psi)-\sum_{H\in\Hy(M):\,z\notin H}b(M|H)\varphi(H)^2,
\end{align}
with empty sums equal to zero.
Thus $\Phi_z^M(\varphi,\psi)$ is the right-hand side of~\eqref{eq:hyperplane-coline} minus its left-hand side.
We say that $\varphi$ is \emph{$z$-centred} if
\begin{align*}
  \sum_{H\in\Hy(M):\,z\notin H}b(M|H)\varphi(H)=0.
\end{align*}
To show \Cref{lem:hyperplane-coline}, it is equivalent to show that $\Phi_z^M(\varphi,\psi)\ge0$ for any $z$-centred $\varphi$ if $r(M)\ge2$.

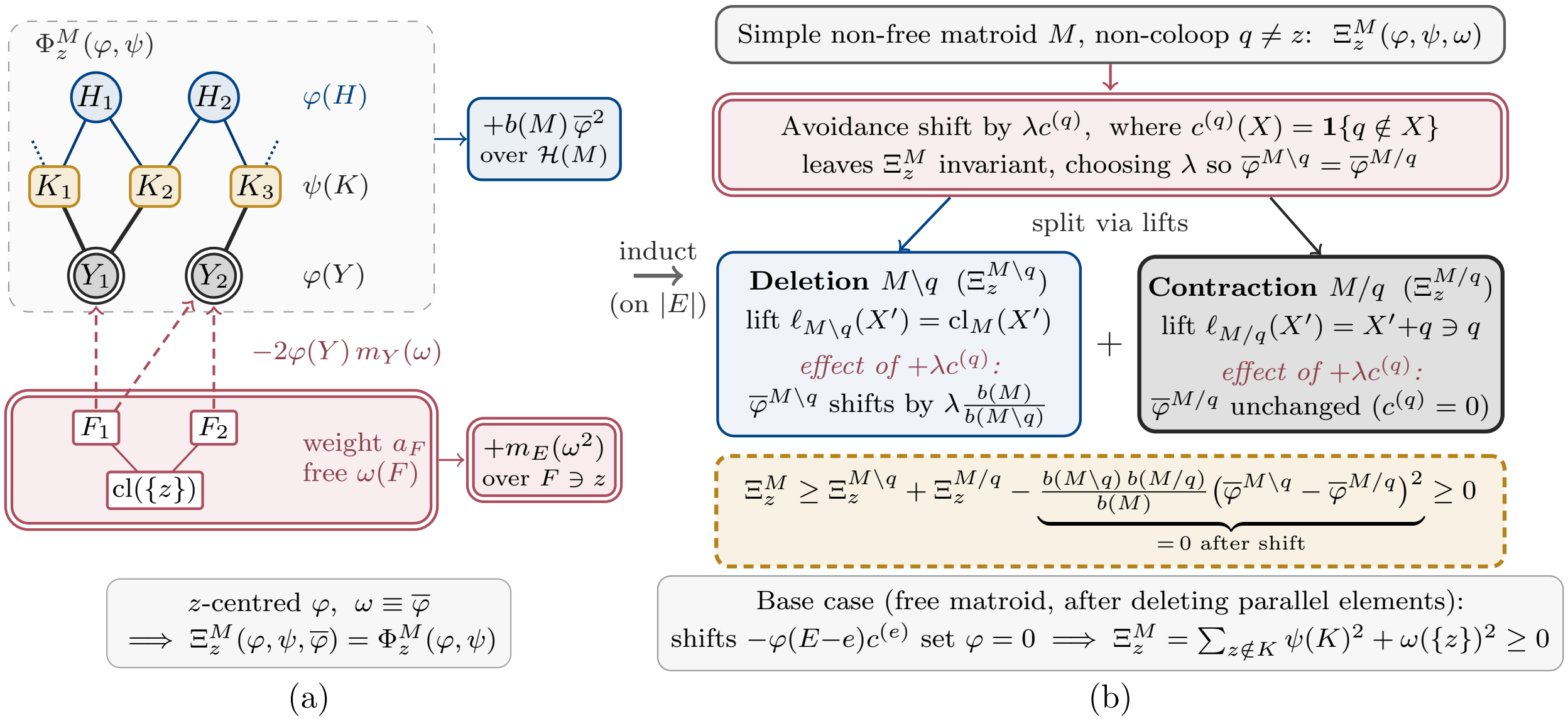
\begin{figure}[t]
\centering
\begin{tikzpicture}[
  every node/.style={font=\small},
  hnode/.style={circle,draw=figblue,fill=figblue!11,thick,minimum size=0.52cm,inner sep=0pt,font=\footnotesize},
  knode/.style={rectangle,rounded corners=3pt,draw=figochre!92!black,fill=figochre!17,thick,minimum width=0.52cm,minimum height=0.42cm,inner sep=0pt,font=\footnotesize},
  ynode/.style={circle,draw=figcharcoal,double,double distance=1.0pt,fill=black!16,thick,minimum size=0.52cm,inner sep=0pt,font=\footnotesize},
  fnode/.style={rectangle,rounded corners=1pt,draw=figrose!92!black,fill=white,thick,minimum width=0.48cm,minimum height=0.35cm,inner sep=1.5pt,font=\scriptsize}
]

\draw[draw=black!40,dashed,fill=black!2,rounded corners=6pt] (0.00,1.76) rectangle (4.48,4.82);
\node[anchor=west,font=\scriptsize,text=black!85] at (0.14,4.58) {$\Phi_z^M(\varphi,\psi)$};

\draw[figblue!85!black,thick] (0.48,3.08) -- (0.92,4.02);
\draw[figblue!85!black,thick,densely dotted] (0.48,3.08) -- (0.24,3.58);
\draw[figblue!85!black,thick] (1.54,3.08) -- (0.92,4.02);
\draw[figblue!85!black,thick] (1.54,3.08) -- (2.16,4.02);
\draw[figblue!85!black,thick] (2.60,3.08) -- (2.16,4.02);
\draw[figblue!85!black,thick,densely dotted] (2.60,3.08) -- (2.84,3.58);

\draw[figcharcoal,very thick] (0.48,3.08) -- (0.92,2.14);
\draw[figcharcoal,very thick] (1.54,3.08) -- (0.92,2.14);
\draw[figcharcoal,very thick] (2.60,3.08) -- (2.16,2.14);

\node[hnode] (H1) at (0.92,4.02) {$H_1$};
\node[hnode] (H2) at (2.16,4.02) {$H_2$};
\node[knode] (K1) at (0.48,3.08) {$K_1$};
\node[knode] (K2) at (1.54,3.08) {$K_2$};
\node[knode] (K3) at (2.60,3.08) {$K_3$};
\node[ynode] (Y1) at (0.92,2.14) {$Y_1$};
\node[ynode] (Y2) at (2.16,2.14) {$Y_2$};

\node[anchor=west,font=\scriptsize,text=figblue!90!black] at (2.96,4.02) {$\varphi(H)$};
\node[anchor=west,font=\scriptsize,text=black!90] at (2.96,3.08) {$\psi(K)$};
\node[anchor=west,font=\scriptsize,text=black!90] at (2.96,2.14) {$\varphi(Y)$};

\draw[draw=figrose!92!black,double,double distance=1.1pt,fill=figrose!10,thick,rounded corners=6pt] (0.00,-0.50) rectangle (4.48,0.90);

\draw[figrose!85!black,semithick] (1.54,-0.12) -- (0.92,0.54);
\draw[figrose!85!black,semithick] (1.54,-0.12) -- (2.16,0.54);

\draw[->,figrose!90!black,thick,densely dashed] (0.92,0.74) -- (0.92,1.82);
\draw[->,figrose!90!black,thick,densely dashed] (1.12,0.72) -- (1.94,1.88);
\draw[->,figrose!90!black,thick,densely dashed] (2.16,0.74) -- (2.16,1.82);

\node[fnode] (F1) at (0.92,0.54) {$F_1$};
\node[fnode] (F2) at (2.16,0.54) {$F_2$};
\node[fnode] (F0) at (1.54,-0.12) {$\cl(\{z\})$};
\node[anchor=west,font=\scriptsize,text=figrose!72!black,align=left] at (2.96,0.20) {weight $a_F$\\[-1pt]free $\omega(F)$};

\node[anchor=west,font=\scriptsize,text=figrose!72!black] at (2.42,1.33) {$-2\varphi(Y)\,m_Y(\omega)$};

\node[draw=figblue,fill=figblue!8,thick,rounded corners=4pt,font=\scriptsize,align=center,inner sep=3.5pt] (meanbox) at (5.64,3.58) {$+b(M)\,\overline\varphi^2$\\[-1pt]{\tiny over $\Hy(M)$}};
\draw[->,figblue,semithick] (4.48,3.58) -- (meanbox.west);

\node[draw=figrose!92!black,double,double distance=1.0pt,fill=figrose!11,thick,rounded corners=4pt,font=\scriptsize,align=center,inner sep=3.5pt] (mEbox) at (5.64,0.20) {$+m_E(\omega^2)$\\[-1pt]{\tiny over $F\ni z$}};
\draw[->,figrose!90!black,semithick,shorten <=1.4pt,shorten >=1.4pt] (4.48,0.20) -- (mEbox.west);

\node[draw=black!35,fill=black!3,rounded corners=4pt,font=\scriptsize,inner sep=4pt,align=center] at (3.16,-1.52) {$z$-centred $\varphi$,\; $\omega\equiv\overline\varphi$\\[1pt]$\implies \Xi_z^M(\varphi,\psi,\overline\varphi)=\Phi_z^M(\varphi,\psi)$};

\node at (3.16,-2.32) {(a)};

\draw[->,very thick,black!60] (6.58,2.14) -- (7.10,2.14);
\node[font=\scriptsize,text=black!85,above] at (6.84,2.18) {induct};
\node[font=\scriptsize,text=black!85,below] at (6.84,2.10) {(on $|E|$)};

\node[draw=black!65,fill=black!4,thick,rounded corners=5pt,font=\scriptsize,align=center,inner sep=4pt,minimum width=8.30cm] (Mbox) at (11.60,4.68) {Simple non-free matroid $M$, non-coloop $q\ne z$:\; $\Xi_z^M(\varphi,\psi,\omega)$};

\node[draw=figrose!92!black,double,double distance=1.1pt,fill=figrose!10,thick,rounded corners=5pt,font=\scriptsize,align=center,inner sep=4pt,minimum width=8.30cm] (shiftbox) at (11.60,3.52) {Avoidance shift by $\lambda c^{(q)}$,\; where $c^{(q)}(X)=\mathbf{1}\{q\notin X\}$\\[1pt]leaves $\Xi_z^M$ invariant, choosing $\lambda$ so $\overline\varphi^{M\del q}=\overline\varphi^{M/q}$};

\draw[->,thick,figrose!90!black,shorten >=1.5pt] (Mbox.south) -- (shiftbox.north);

\node[anchor=west,draw=figblue,fill=figblue!6,thick,rounded corners=5pt,font=\scriptsize,align=center,inner xsep=2.5pt,inner ysep=2.5pt,minimum width=3.82cm,minimum height=1.84cm] (delbox) at (7.45,1.42) {\textbf{Deletion $M\del q$}\; ($\Xi_z^{M\del q}$)\\[1.5pt]lift $\ell_{M\del q}(X')=\cl_M(X')$\\[2pt]{\color{figrose!75!black}\itshape effect of $+\lambda c^{(q)}$:}\\[0.5pt]$\overline\varphi^{M\del q}$ shifts by $\lambda\tfrac{b(M)}{b(M\del q)}$};

\node[anchor=east,draw=figcharcoal,fill=black!12,very thick,rounded corners=5pt,font=\scriptsize,align=center,inner xsep=2.5pt,inner ysep=2.5pt,minimum width=3.82cm,minimum height=1.84cm] (conbox) at (15.75,1.42) {\textbf{Contraction $M/q$}\; ($\Xi_z^{M/q}$)\\[1.5pt]lift $\ell_{M/q}(X')=X'{+}q\ni q$\\[2pt]{\color{figrose!75!black}\itshape effect of $+\lambda c^{(q)}$:}\\[0.5pt]$\overline\varphi^{M/q}$ unchanged ($c^{(q)}=0$)};

\path (delbox.east) -- (conbox.west) node[midway,font=\normalsize,text=black!85] {$+$};

\draw[->,thick,figblue,shorten <=1.5pt] ([xshift=-1.65cm]shiftbox.south) -- (delbox.north);
\draw[->,thick,figcharcoal,shorten <=1.5pt] ([xshift=1.65cm]shiftbox.south) -- (conbox.north);
\node[font=\scriptsize,text=black!85] at (11.60,2.68) {split via lifts};

\node[draw=figochre!88!black,densely dashed,fill=figochre!12,very thick,rounded corners=4pt,font=\scriptsize,align=center,inner sep=4pt,minimum width=8.30cm] (splitbox) at (11.60,-0.34) {$\Xi_z^M \ge \Xi_z^{M\del q}+\Xi_z^{M/q} - \underbrace{\tfrac{b(M\del q)\,b(M/q)}{b(M)}\bigl(\overline\varphi^{M\del q}-\overline\varphi^{M/q}\bigr)^2}_{=\,0\text{ after shift}} \ge 0$};

\node[draw=black!40,fill=black!3,rounded corners=4pt,font=\scriptsize,align=center,inner sep=4pt,minimum width=8.30cm] (basebox) at (11.60,-1.52) {Base case (free matroid, after deleting parallel elements):\\[1pt]shifts $-\varphi(E{-}e)c^{(e)}$ set $\varphi=0 \implies \Xi_z^M=\sum_{z\notin K}\psi(K)^2+\omega(\{z\})^2\ge0$};

\node at (11.60,-2.32) {(b)};

\end{tikzpicture}
\caption{An illustration of the proof of the hyperplane--coline Poincar\'e inequality (\Cref{lem:hyperplane-coline}) in \Cref{sec:forms}.
(a)~To drop the $z$-centring hypothesis on $\Phi_z^M(\varphi,\psi)$, we form the augmented form $\Xi_z^M(\varphi,\psi,\omega)$ in~\eqref{eq:pf-xi-def} by attaching free values $\omega(F)$ on the $z$-containing flats $F\ni z$ (double-bordered rose box) with M\"obius-inverted weights $a_F$, coupled to each $z$-containing hyperplane $Y$ via $-2\varphi(Y)\,m_Y(\omega)$ and to the top flat via $m_E(\omega^2)$, together with the global term $b(M)\,\overline\varphi^2$.
When $\varphi$ is $z$-centred and $\omega\equiv\overline\varphi$, the augmentation vanishes and $\Xi_z^M=\Phi_z^M$.
(b)~For the induction on $|E|$ (\Cref{lem:pf-xi-positive}), after deleting parallel elements and picking a non-coloop $q\ne z$, an avoidance shift by $\lambda c^{(q)}$ leaves $\Xi_z^M$ unchanged (\Cref{lem:pf-invariance}) and leaves $\overline\varphi^{M/q}$ fixed (as every lifted hyperplane $\ell_{M/q}(H')=H'+q$ contains $q$), while shifting $\overline\varphi^{M\del q}$ to match $\overline\varphi^{M/q}$.
Splitting along the flat lifts $\ell_{M\del q}$ and $\ell_{M/q}$ (\Cref{lem:pf-b-split,lem:pf-phi-dc,lem:pf-split,lem:pf-deletion-contraction}) then kills the non-positive discrepancy term and reduces nonnegativity to the two smaller minors, terminating at free matroids where avoidance shifts zero out $\varphi$.}
\label{fig:forms-proof}
\end{figure}

The proof has three steps.
\begin{enumerate}
\item In \Cref{sec:pf-dc}, we examine how $\Phi_z^M$ behaves under deletion
$M\del q$ and contraction $M/q$ of an element $q\ne z$. For any flat $X$, the
NBC basis counts $b(M|X)$ split between the two minors (\Cref{lem:pf-b-split}),
and pulling $\varphi$ and $\psi$ back along the flat lifts bounds
$\Phi_z^M$ from below by the sum of its counterparts on $M\del q$ and $M/q$
(\Cref{lem:pf-phi-dc}), but $z$-centring is not preserved on the two minors.
\item In \Cref{sec:pf-weights}, we define weights $a_F$ on the $z$-containing flats $F$ by M\"obius inversion, and weighted sums $m_X(\omega)$ of a function $\omega$ on these flats.
The weighted sums satisfy a weighted hyperplane identity (\Cref{lem:pf-cut}), which shows that they split between $M\del q$ and $M/q$ (\Cref{lem:pf-split}).
\item In \Cref{sec:pf-rooted}, we define an augmented form $\Xi_z^M(\varphi,\psi,\omega)$ using the weights $a_F$,
  where $\omega$ is a free function defined over $z$-containing flats.
  The advantage of $\Xi_z^M(\varphi,\psi,\omega)$ is that it is non-negative unconditionally (\Cref{lem:pf-xi-positive}).
  In its split into the deletion and contraction, there is an extra non-positive term (\Cref{lem:pf-deletion-contraction}), which can be cancelled by appropriate avoidance shifts.
  These shifts do not change the form (\Cref{lem:pf-invariance}).
\end{enumerate}
\Cref{fig:forms-proof} summarises the structure of the augmented form and the deletion--contraction induction step.

\subsection{Deletion and contraction}\label{sec:pf-dc}

The main proof strategy is by induction on the deletion $M\del q$ and
contraction $M/q$ for $q\in E-z$. Throughout this subsection, suppose $M$ is
simple, and $q\in E-z$ is not a coloop of $M$.
Then both $M\del q$ and $M/q$ are loopless and contain $z$, and $\{q\}$ is a
flat of $M$. Moreover, $r(M\del q)=r(M)$, and $r(M/q)=r(M)-1$.
For $N\in\{M\del q,M/q\}$, let $X'$ be a flat of $N$. By \Cref{prop:minors},
\begin{align*}
  X'&=\cl_{M\del q}(X')=\cl_M(X')-q, && X'\in\Lat(M\del q);\\
  X'&=\cl_{M/ q}(X')=\cl_M(X'+q)-q,  && X'\in\Lat(M/q).
\end{align*}
Accordingly, for each minor, we define the \emph{lift} of $X'$ to be the
following flat of $M$:
\begin{align*}
  \ell_{M\del q}(X')&\defeq\cl_M(X')=X'\text{ or }X'+q, && X'\in\Lat(M\del q);\\
  \ell_{M/q}(X')&\defeq\cl_M(X'+q)=X'+q,                  && X'\in\Lat(M/q).
\end{align*}
Lifts have the following properties.
\begin{itemize}
\item \emph{Injectivity}: In both cases $\ell_N(X')-q=X'$. Thus, if
$\ell_N(X')=\ell_N(Y')$ then $X'=Y'$.
\item \emph{Preservation of elements}: In both cases
$\ell_N(X')-q=X'\subseteq\cl_M(X')\subseteq\ell_N(X')$. Hence, for every $p\in
E-q$, the sets $X'$, $\cl_M(X')$, and $\ell_N(X')$ all contain $p$ or all avoid
$p$. In particular, lifts preserve whether a flat contains $z$.
\item \emph{Monotonicity}: inherited from $\cl_M$.
\item \emph{Preservation of corank}: We have $r_{M\del
q}(X')=r_M(\ell_{M\del q}(X'))$ and $r_{M/q}(X')=r_M(\ell_{M/q}(X'))-1$.
Since $r(M\del q)=r(M)$ and $r(M/q)=r(M)-1$, lifts preserve the corank
$r(N)-r_N(X')$ of a flat $X'$ of $N$.
\end{itemize}

\begin{lemma}\label{lem:pf-b-split}
For every flat $X$ of $M$,
\begin{align}\label{eqn:bmx}
  b(M|X)=\sum_{N\in\{M\del q,M/q\}}\ \sum_{X'\in\Lat(N):\,\ell_N(X')=X}b(N|X').
\end{align}
\end{lemma}

\begin{proof}
  Since lifts are injective, the right-hand side has at most two terms. We
  consider two cases.
  \begin{itemize}
    \item $q\notin X$: Every lift to a flat of $M$ from $M/q$ contains $q$, so
    no flat of $M/q$ lifts to $X$. The only flat of $M\del q$ that can lift to
    $X$ is $X$ itself, which is a flat of $M\del q$ by \Cref{prop:minors}, and
    $\ell_{M\del q}(X)=\cl_M(X)=X$. As $(M\del q)|X=M|X$, the lemma follows.
    \smallskip
    \item $q\in X$: In this case, the only flat of either $M\del q$ or $M/q$
    that can lift to $X$ is $X-q$. The set $X-q$ is indeed a flat of both
    minors, by \Cref{prop:minors}. For $M/q$, we get $\ell_{M/q}(X-q)=X$
    and $(M/q)|(X-q)=(M|X)/q$. For $M\del q$, the lift is $\ell_{M\del
    q}(X-q)=\cl_M(X-q)$, which equals $X$ if and only if $q\in\cl_M(X-q)$, that
    is, if and only if $q$ is not a coloop of $M|X$. Thus, we get two subcases:
    \begin{itemize}
      \item $q$ is a coloop of $M|X$: only $X-q\in\Lat(M/q)$ lifts to $X$,
      so the right-hand side equals $b((M|X)/q)$. The lemma follows from
      \Cref{prop:last-element}\ref{it:last-dc}.
      \item $q$ is not a coloop of $M|X$: both $X-q\in\Lat(M\del
      q)$ and $X-q\in\Lat(M/q)$ lift to $X$, so, given also
      that $(M\del q)|(X-q)=(M|X)\del q$, the right-hand side
      equals $b((M|X)\del q)+b((M|X)/q)$. The lemma follows from
      \Cref{prop:last-element}\ref{it:last-dc} for $M|X$ and $q$, using that
      $\{q\}$ is a flat of $M|X$ inherited from $M$.\qedhere
    \end{itemize}
  \end{itemize}
\end{proof}

Let $k\ge0$ be an integer, and let $h$ be a function on the flats of $M$ of corank $k$.
Since lifts preserve corank, multiplying \Cref{lem:pf-b-split} by $h(X)$ and summing over the flats $X$ of $M$ of corank $k$ gives
\begin{align}\label{eq:pf-corank-split}
  \sum_Xb(M|X)\,h(X)=\sum_{N\in\{M\del q,M/q\}}\ \sum_{X'}b(N|X')\,h\bigl(\ell_N(X')\bigr),
\end{align}
where $X$ and $X'$ run over the flats of corank $k$ in $M$ and in $N$.

For a loopless matroid $M$ and a function $\varphi$ on $\Hy(M)$, let
\begin{align}\label{eq:pf-bar-phi}
  \overline\varphi\defeq\frac1{b(M)}\sum_{H\in\Hy(M)}b(M|H)\varphi(H),
\end{align}
which we call the \emph{normalised hyperplane sum} of $\varphi$.
For $N\in\{M\del q,M/q\}$, a function $\varphi$ on $\Hy(M)$, and a function $\psi$ on the $z$-avoiding colines of $M$, assign to each hyperplane and each $z$-avoiding coline of $N$ the value at its lift:
\begin{align*}
  \varphi^N(H')\defeq\varphi\bigl(\ell_N(H')\bigr)\quad(H'\in\Hy(N))\quad\text{and}\quad\psi^N(K')\defeq\psi\bigl(\ell_N(K')\bigr)\quad(K'\in\Co(N),\ z\notin K'),
\end{align*}
and write $\overline\varphi^N$ for the normalised hyperplane sum of $\varphi^N$ in $N$.

\begin{lemma}\label{lem:pf-phi-dc}
Let $\varphi$ be a function on $\Hy(M)$ and $\psi$ a function on the $z$-avoiding colines of $M$.
\begin{enumerate}[label=(\alph*)]
\item\label{it:dc-sums} $b(M)=b(M\del q)+b(M/q)$ and $b(M)\,\overline\varphi=b(M\del q)\,\overline\varphi^{M\del q}+b(M/q)\,\overline\varphi^{M/q}$.
\item\label{it:dc-phi} $\Phi_z^M(\varphi,\psi)\ge\Phi_z^{M\del q}\bigl(\varphi^{M\del q},\psi^{M\del q}\bigr)+\Phi_z^{M/q}\bigl(\varphi^{M/q},\psi^{M/q}\bigr)$.
\end{enumerate}
\end{lemma}

\begin{proof}
For~\ref{it:dc-sums}, apply~\eqref{eq:pf-corank-split} with
$k=0$ (the flat $E$) and $h=1$, and with $k=1$ and $h=\varphi$,
using~\eqref{eq:pf-bar-phi}. Note that the first identity also appears as
\Cref{prop:last-element}\ref{it:last-dc}.

For~\ref{it:dc-phi}, we split the hyperplane terms and the coline terms of $\Phi_z^M(\varphi,\psi)$ in~\eqref{eq:pf-Phi-def} between $M\del q$ and $M/q$, and then compare the coline terms one coline at a time.
As lifts preserve whether a flat contains $z$, applying~\eqref{eq:pf-corank-split} with $k=1$ and $h(H)=\mathbf{1}\{z\notin H\}\varphi(H)^2$, and with $k=2$ and $h(K)=\mathbf{1}\{z\notin K\}B_K(\varphi,\psi)$, gives
\begin{align}
  \sum_{H\in\Hy(M):\,z\notin H}b(M|H)\varphi(H)^2&=\sum_{N\in\{M\del q,M/q\}}\ \sum_{H'\in\Hy(N):\,z\notin H'}b(N|H')\varphi^N(H')^2,\label{eq:pf-dc-hyperplanes}\\
  \sum_{K\in\Co(M):\,z\notin K}b(M|K)B_K(\varphi,\psi)&=\sum_{N\in\{M\del q,M/q\}}\ \sum_{K'\in\Co(N):\,z\notin K'}b(N|K')B_{\ell_N(K')}(\varphi,\psi),\label{eq:pf-dc-colines}
\end{align}
where the first identity also uses $\varphi^N(H')=\varphi(\ell_N(H'))$.

For $N\in\{M\del q,M/q\}$ and a $z$-avoiding coline $K'$ of $N$, let $\Hy^N_{K'}\defeq\{H'\in\Hy(N):K'<H'\}$, and let $B^N_{K'}$ be defined by~\eqref{eq:pf-Phi-def} in $N$, that is, with $\Hy^N_{K'}$ in place of $\Hy_K$.
We claim that
\begin{align}\label{eq:pf-dc-coline}
  B_{\ell_N(K')}(\varphi,\psi)\ge B^N_{K'}(\varphi^N,\psi^N).
\end{align}
To see the claim, let $K\defeq\ell_N(K')$.
As lifts satisfy injectivity, monotonicity, and corank preservation,
$H'\mapsto\ell_N(H')$ is an injection from $\Hy^N_{K'}$ into $\Hy_K$.
Hence
\begin{align*}
  B_K(\varphi,\psi)-B^N_{K'}(\varphi^N,\psi^N)
  &=\sum_{H\in\Hy_K}\bigl(\varphi(H)-\psi(K)\bigr)^2-\sum_{H'\in\Hy^N_{K'}}\bigl(\varphi(\ell_N(H'))-\psi(K)\bigr)^2\\
  &=\sum_{H\in\Hy_K\minus\ell_N(\Hy^N_{K'})}\bigl(\varphi(H)-\psi(K)\bigr)^2\ge0,
\end{align*}
where the second equality is because $H'\mapsto\ell_N(H')$ is injective.
Finally, the lemma follows from substituting~\eqref{eq:pf-dc-hyperplanes} and~\eqref{eq:pf-dc-colines} into~\eqref{eq:pf-Phi-def}, and applying~\eqref{eq:pf-dc-coline} with $b(N|K')>0$ (\Cref{prop:nbc-count}).
\end{proof}

\Cref{lem:pf-phi-dc}\ref{it:dc-phi} alone does not yield $\Phi_z^M(\varphi,\psi)\ge0$ by induction on $|E|$.
Even when $\varphi$ is $z$-centred on $M$, the induced functions $\varphi^{M\del q}$ and $\varphi^{M/q}$ need not be $z$-centred on $M\del q$ and $M/q$, and $\Phi_z^N$ can be negative without centring.
To drop the centring hypothesis,
we will introduce an augmented form $\Xi_z^M(\varphi,\psi,\omega)$ where $\omega$ is an arbitrary function over $z$-containing flats.
This form agrees with $\Phi_z^M(\varphi,\psi)$ when $\varphi$ is $z$-centred and $\omega=\overline\varphi$.
To do so, we need to define some flat weights so that these terms split under deletion and contraction cleanly, which we do next.


\subsection{Assign weights to the flats containing \texorpdfstring{$z$}{z}}\label{sec:pf-weights}

For flats $A\le F$ of $M$, the minor $(M|F)/A$ has rank $r(F)-r(A)$ by
\Cref{prop:minors}. Furthermore, by \Cref{cor:interval}, it is loopless and
its lattice of flats, $\Lat((M|F)/A)$, is isomorphic to the interval $[A,F]$
of $\Lat(M)$.

Let $b_M(A,F)\defeq b((M|F)/A)$ be the number of NBC bases of $(M|F)/A$, so that
$b_M(\varnothing,F)=b(M|F)$ and $b_M(A,A)=1$. We may omit the subscript $M$ when
it is clear from the context.

Let $\mu$ be the M\"obius function of $\Lat(M)$, which is defined for flats $A\le F$ recursively by
\begin{align*}
  \mu(A,A)\defeq1\qquad\text{and}\qquad\mu(A,F)\defeq-\sum_{G\in\Lat(M):\,A\le G<F}\mu(A,G)\quad\text{if }A<F.
\end{align*}
Then, by \cite[Proposition~7.4.5]{Bjo92}, applied to the minor $(M|F)/A$ and its top flat $F\minus A$,
\begin{align}\label{eq:pf-mobius}
  b(A,F)=(-1)^{r(F)-r(A)}\mu(A,F).
\end{align}
Hence $b(A,F)$ depends only on the interval $[A,F]$ of $\Lat(M)$ and the rank
of $(M|F)/A$.

For every $z$-containing flat $X$ of $M$, define its weight $a_X\in\RR$ recursively in order of increasing rank by
\begin{align}\label{eq:pf-a-def}
  \sum_{F\in\Lat(M):\,z\in F\le X}a_F\,b(F,X)=b(M|X).
\end{align}
In other words, as $b(X,X)=1$,
\begin{align*}
  a_X = b(M|X) -    \sum_{F\in\Lat(M):\,z\in F < X}a_F\,b(F,X).
\end{align*}
Thus $a_X$ counts the NBC bases of $M|X$ that are new at $X$.
Indeed, for each $z$-containing flat $F<X$,
$a_F$ counts the number of NBC bases that are new at $F$ in $M|F$,
each of which can be extended in $b(F,X)$ ways in $M|X$.
In fact, $a_X$ is Crapo's beta invariant $\beta(M|X)$, which is nonnegative~\cite[Theorem~II]{Cra67}.
We do not use this fact.

The weight $a_F$ partitions the set of NBC bases in $M|X$ in a canonical way,
by assigning $a_Fb(F,X)$ NBC bases to $F$.
See~\cite[Theorem~4.25]{GlV18} for more details.
For a function $\omega$ on the $z$-containing flats of $M$ and a flat $X$ of $M$, let
\begin{align}\label{eq:pf-m-def}
  m_X(\omega)\defeq\sum_{F\in\Lat(M):\,z\in F\le X}a_F\,b(F,X)\,\omega(F).
\end{align}
Thus $m_X(\omega)$ depends only on the values of $\omega$ at the flats $F\le X$, and $m_X(\omega)=0$ if $z\notin X$.
Moreover, $m_X(1)=b(M|X)$ if $z\in X$, by~\eqref{eq:pf-a-def}.
When we need to point out the ambient matroid $M$, we write $a^M_F$ and $m^M_X$ instead.

For $p\in E$ and a flat $X$ of $M$, let $c^{(p)}(X)\defeq\mathbf{1}\{p\notin X\}$, which we call the \emph{avoidance indicator} of~$p$.
Products such as $c^{(p)}\omega$ are taken pointwise.
A key point of introducing $m_X$ is the following \emph{weighted hyperplane identity}.

\begin{lemma}\label{lem:pf-cut}
Let $X$ be a flat of $M$, and $p\in X$.
For every function $\omega$ on $z$-containing flats of $M$,
\begin{align*}
  m_X\bigl(c^{(p)}\omega\bigr)=\sum_{Y\in\Hy(M|X):\,p\notin Y}m_Y(\omega).
\end{align*}
\end{lemma}

\begin{proof}
Let $F\le X$ be a $z$-containing flat of $M$ with $p\notin F$. By
\Cref{cor:interval}, the matroid $(M|X)/F$ is loopless. It has rank at least
one since $p\in X\minus F$. Through the isomorphism of \Cref{cor:interval}, its
hyperplanes correspond to the hyperplanes $Y$ of $M|X$ with $Y\ge F$.

We generalize \Cref{prop:first-element} using the order independence of $b$
(\Cref{prop:nbc-count}). For every loopless matroid $M$ of rank at least one and
every $i\in E$,
\begin{align}\label{eq:hyperplane-identity}
  \sum_{H\in\Hy(M):\,i\notin H}b(M|H)=b(M).
\end{align}
This is known as Weisner's hyperplane identity~\cite{Wei35}.

Applying \eqref{eq:hyperplane-identity} to $(M|X)/F$ with $i=p$ gives
\begin{align*}
  b(F,X)=\sum_{Y\in\Hy(M|X):\,F\le Y,\,p\notin Y}b(F,Y).
\end{align*}
Therefore,
\begin{align*}
  m_X\bigl(c^{(p)}\omega\bigr)
  &=\sum_{F:\,z\in F\le X,\,p\notin F}a_F\,b(F,X)\,\omega(F)\\
  &=\sum_{F:\,z\in F\le X,\,p\notin F}a_F\sum_{Y\in\Hy(M|X):\,F\le Y,\,p\notin Y}b(F,Y)\,\omega(F)\\
  &=\sum_{Y\in\Hy(M|X):\,p\notin Y}\ \sum_{F:\,z\in F\le Y}a_F\,b(F,Y)\,\omega(F)
  =\sum_{Y\in\Hy(M|X):\,p\notin Y}m_Y(\omega),
\end{align*}
where $F$ runs over the flats of $M$.
\end{proof}

Now suppose that $M$ is simple, and $q\in E-z$ is not a coloop of $M$, and recall the lifts $\ell_N$ for $N\in\{M\del q,M/q\}$ from \Cref{sec:pf-dc}.
For a function $\omega$ on the $z$-containing flats of $M$ and $N\in\{M\del q,M/q\}$, let $\omega^N(F')\defeq \omega(\cl_M(F'))$ for every $z$-containing flat $F'$ of $N$.
Note that unlike $\varphi^N$ and $\psi^N$, here we use $\cl_M(F')$ rather than $\ell_N(F')$, which can differ from it when $N=M/q$, because \Cref{lem:pf-split} needs it.

\begin{lemma}\label{lem:pf-split}
Suppose $M$ is simple, and $q\in E-z$ is not a coloop of $M$.
Then for every flat $X$ of $M$ and every function $\omega$ on the $z$-containing flats of $M$,
\begin{align*}
  m_X(\omega)=\sum_{N\in\{M\del q,M/q\}}\ \sum_{X'\in\Lat(N):\,\ell_N(X')=X}m^N_{X'}(\omega^N).
\end{align*}
\end{lemma}

\begin{proof}
We do an induction on $r(X)$. Note that the base case $r(X)=0$ happens when
$X=\varnothing$ and gives $0=0$.

Let $\widetilde m_X(\omega)$ denote the right-hand side.
Note that similar to \eqref{eqn:bmx}, the RHS can have at most two terms.
For every flat $F'\le X'$ of $N$ with $\ell_N(X')=X$, we have $\cl_M(F')\subseteq\ell_N(F')\subseteq X$.
Hence, both $m_X(\omega)$ and $\widetilde m_X(\omega)$, which are linear in
$\omega$, depend only on the values of $\omega$ at the $z$-containing flats
$F\le X$. Both vanish if $z\notin X$.
Suppose that $z\in X$.
We prove $m_X(\omega)=\widetilde m_X(\omega)$ for the following functions $\omega$:
\begin{enumerate}[label=(\roman*)]
\item\label{it:span-one} the constant function $\mathbf{1}$,
\item\label{it:span-cut} the functions $c^{(p)}h$ with $p\in X-q$ and $h$ any function on the $z$-containing flats of $M$, and
\item\label{it:span-q} the function $c^{(q)}$, if $q\in X$ and $q$ is a coloop of $M|X$.
\end{enumerate}
These functions span all functions on the $z$-containing flats $F\le X$.
To see this, we just need to show that for any $F$, the indicator function
$\delta_F$ is in the span. If $p\not\in F$ for some $p\in X-q$, then
$\delta_F=c^{(p)}\delta_F$, which is of the form~\ref{it:span-cut}. Otherwise
$F\supseteq X-q$, which leaves two cases:
\begin{itemize}
  \item $q\notin X$, or $q\in X$ and $q$ is not a coloop of $M|X$. Then, $X-q$
  is either the same as $X$ or not a flat, so the only exceptional flat is $X$.
  Modulo the functions in~\ref{it:span-cut}, $\delta_X\equiv\mathbf{1}$.
  \item $q\in X$ and $q$ is a coloop of $M|X$. Then $X-q$ is
  a flat, since $q\notin\cl_M(X-q)$, and the exceptional flats
  are $X-q$ and $X$. Modulo the functions in~\ref{it:span-cut},
  $c^{(q)}\equiv\delta_{X-q}$, since $c^{(q)}(X-q)=1$ and $c^{(q)}(X)=0$,
  and $\mathbf{1}\equiv\delta_X+\delta_{X-q}$. Hence, $\delta_{X-q}$ and
  $\delta_X\equiv\mathbf{1}-c^{(q)}$ are also in the span.
\end{itemize}

For~\ref{it:span-one},  it follows from~\eqref{eq:pf-a-def}, and
\Cref{lem:pf-b-split}.

For~\ref{it:span-cut}, recall that for a flat $F'\le X'$ of $N$, $F'\subseteq
\cl_M(F')\subseteq F'+q$ by \Cref{prop:minors}. As $p\ne q$, $\cl_M(F')$
contains $p$ if and only if $F'$ does. Thus $(c^{(p)}h)^N=c^{(p)}h^N$, where
$c^{(p)}$ on the right is the avoidance indicator of $p$ in $N$. Because lifts
preserve every element $p\in X-q$, every flat $X'$ of $N$ with $\ell_N(X')=X$
contains $p$. So, \Cref{lem:pf-cut} for $M$ and for $N$ gives
\begin{align*}
  m_X\bigl(c^{(p)}h\bigr)&=\sum_{Y\in\Hy(M|X):\,p\notin Y}m_Y(h),\\
  \widetilde m_X\bigl(c^{(p)}h\bigr)&=\sum_{N\in\{M\del q,M/q\}}\ \sum_{X'\in\Lat(N):\,\ell_N(X')=X}\ \sum_{Y'\in\Hy(N|X'):\,p\notin Y'}m^N_{Y'}\bigl(h^N\bigr).
\end{align*}
Applying the induction hypothesis on flat $Y$, which satisfies $r(Y)<r(X)$,
we get $m_Y(h)=\widetilde m_Y(h)$. It then suffices to show that $\widetilde
m_X(c^{(p)}h)=\sum_{Y\in\Hy(M|X):\,p\notin Y}\widetilde m_Y(h)$.

This follows from the fact that the map $(X',Y')\mapsto Y'$ is a bijection
from the pairs in the sum above onto the flats $Y'$ of $N$, whose lift
$Y\defeq\ell_N(Y')$ is a hyperplane of $M|X$ with $p\notin Y$. In order to see
this, first note that $\ell_N$ takes a flat of $N$ to a flat of $M$. We prove
inclusion in both directions.
\begin{itemize}
  \item $\subseteq$: As lifts satisfy monotonicity,
  $Y'\subseteq\ell_N(Y')\subseteq\ell_N(X')=X$, so $Y$ is a flat of $M|X$
  inherited from $M$. By \Cref{prop:minors}, and by corank preservation of the
  lifts of $X'$ and $Y'$,
  \begin{align*}
    r(M|X)-r_{M|X}(Y)=r_M(X)-r_M(Y)&=\bigl(r(M)-r_M(Y)\bigr)-\bigl(r(M)-r_M(X)\bigr)\\
      &=\bigl(r(N)-r_N(Y')\bigr)-\bigl(r(N)-r_N(X')\bigr)\\
      &=r(N|X')-r_{N|X'}(Y')=1,
  \end{align*}
  since $Y'$ is a hyperplane of $N|X'$. Thus, $Y$ is a hyperplane of $M|X$.
  Finally, $p\notin Y'$ implies $p\notin Y$ by element preservation.
  \item $\supseteq$: Let $Y'$ be a flat of $N$ whose lift $Y\defeq\ell_N(Y')$ is a
  hyperplane of $M|X$ with $p\notin Y$. Note that $Y'+p\subseteq X-q$.
  We claim that $X-q$ is a flat of $N$ with $\ell_N(X-q)=X$.
  \begin{itemize}
    \item $N=M/q$: We have $q\in Y=Y'+q\subseteq X$, and $(X-q)+q=X$ is a flat
    of $M$, so the claim follows from \Cref{prop:minors}.
    \item $N=M\del q$: By \Cref{prop:minors}, $\cl_M(X-q)\subseteq
    X$ shows that $X-q$ is a flat of $N$. Also,
    $\ell_N(X-q)=\cl_M(X-q)\supseteq\cl_M(Y'+p)\supseteq Y+p$, so
    $\cl_M(X-q)\supseteq\cl_M(Y+p)=X$, as $Y$ is a hyperplane of $M|X$ and $p\in
    X-Y$.
  \end{itemize}
  Similar to the case for $\subseteq$, by corank preservation of the
  lifts of $X-q$ and $Y'$, and because $Y'\subseteq X-q$, we have
  $r(N|(X-q))-r_{N|(X-q)}(Y')=r(M|X)-r_{M|X}(Y)=1$. Hence, $Y'$ is a hyperplane
  of $N|(X-q)$, and $p\notin Y'$ since $p\notin Y$. By injectivity, $X'=X-q$ is
  the only flat that lifts to $X$.
\end{itemize}

For~\ref{it:span-q}, as $q$ is a coloop of $M|X$, we have
$q\notin\cl_{M|X}(X-q)=X-q$, so the flat $X-q$ is the unique hyperplane
of $M|X$ avoiding $q$, and it contains $z$. Hence \Cref{lem:pf-cut} gives
$m_X(c^{(q)})=m_{X-q}(1)=b(M|(X-q))$, and $b(M|(X-q))=b(M|X)$ by the hyperplane
identity~\eqref{eq:hyperplane-identity} for $M|X$ and $i=q$. On the other
hand, as in \Cref{lem:pf-b-split}, the only flat that lifts to $X$ is $X-q$
in $M/q$, and every flat $F'\le X-q$ of $M/q$ satisfies $\cl_M(F')\subseteq
X-q$, so $(c^{(q)})^{M/q}=1$ at these flats. Hence $\widetilde
m_X(c^{(q)})=m^{M/q}_{X-q}(1)=b((M/q)|(X-q))=b(M|X)$ by \Cref{lem:pf-b-split}.
\end{proof}

\subsection{The augmented form}\label{sec:pf-rooted}

Throughout this subsection, $\varphi$ is a function on $\Hy(M)$, $\psi$ is a function on the $z$-avoiding colines of $M$, $\omega$ is a function on the $z$-containing flats of $M$, and $\overline\varphi$ is the normalised hyperplane sum~\eqref{eq:pf-bar-phi} on $M$.
To drop the $z$-centring hypothesis, we augment $\Phi_z^M(\varphi,\psi)$ with terms that vanish when $\varphi$ is $z$-centred and $\omega=\overline\varphi$, yielding a form that is unconditionally nonnegative and invariant under shifts by the avoidance indicators $c^{(p)}$ (which will let us both remove the discrepancy between $M\del q$ and $M/q$ under deletion and contraction and reduce free matroids to $\varphi=0$).
Because avoidance indicators vary across the $z$-containing flats, we allow $\omega$ to vary freely over these flats and weight it via $m_X$, so that the added terms both respect avoidance shifts (\Cref{lem:pf-cut}) and split cleanly under deletion and contraction (\Cref{lem:pf-split}).

Specifically, define the \emph{augmented form}
\begin{align}\label{eq:pf-xi-def}
  \Xi_z^M(\varphi,\psi,\omega)\defeq\Phi_z^M(\varphi,\psi)+m_E(\omega^2)-2\sum_{H\in\Hy(M):\,z\in H}\varphi(H)\,m_H(\omega)+b(M)\,\overline\varphi^2,
\end{align}
where $\omega^2$ is the pointwise square of $\omega$.
When $\omega$ is the constant function $\overline\varphi$,~\eqref{eq:pf-m-def} and~\eqref{eq:pf-a-def} give $m_X(\omega)=\overline\varphi\,b(M|X)$ and $m_X(\omega^2)=\overline\varphi^2b(M|X)$ for every $z$-containing flat $X$, so~\eqref{eq:pf-xi-def} and~\eqref{eq:pf-bar-phi} give
\begin{align}\label{eq:pf-xi-centred}
  \Xi_z^M(\varphi,\psi,\overline\varphi)
  &=\Phi_z^M(\varphi,\psi)+2b(M)\,\overline\varphi^2-2\overline\varphi\sum_{H\in\Hy(M):\,z\in H}b(M|H)\varphi(H)\notag\\
  &=\Phi_z^M(\varphi,\psi)+2\overline\varphi\sum_{H\in\Hy(M):\,z\notin H}b(M|H)\varphi(H).
\end{align}
In particular, $\Xi_z^M(\varphi,\psi,\overline\varphi)=\Phi_z^M(\varphi,\psi)$ whenever $\varphi$ is $z$-centred.

By~\eqref{eq:pf-m-def}, the terms in~\eqref{eq:pf-xi-def} that involve the value $\omega(F)$ of a $z$-containing flat $F$ are
\begin{align*}
  a_F\Bigl(b(F,E)\,\omega(F)^2-2\omega(F)\sum_{H\in\Hy(M):\,H\ge F}b(F,H)\varphi(H)\Bigr),
\end{align*}
which compare $\omega(F)$ with the values of $\varphi$ on the hyperplanes containing $F$.
The values $\omega(F)$ are free.
Minimising over them would replace these terms by $-a_F\bigl(\sum_{H\ge F}b(F,H)\varphi(H)\bigr)^2/b(F,E)$, which do not split under deletion and contraction, whereas for fixed $\omega$ the weighted sums split by \Cref{lem:pf-split}.

For $p\in E$ and $\kappa\in\RR$, let $(\varphi,\psi,\omega)+\kappa c^{(p)}$ denote the triple obtained by adding $\kappa c^{(p)}(X)$ to the values of $\varphi$, $\psi$, and $\omega$ at every flat $X$ in their domains.
We call this an \emph{avoidance shift}.

\begin{lemma}\label{lem:pf-invariance}
For every $p\in E$ and every $\kappa\in\RR$,
\begin{align*}
  \Xi_z^M\bigl((\varphi,\psi,\omega)+\kappa c^{(p)}\bigr)=\Xi_z^M(\varphi,\psi,\omega).
\end{align*}
\end{lemma}

\begin{proof}
  Let $v\defeq(\varphi,\psi,\omega)$ and $c$ denote the triple of restrictions of $c^{(p)}$ to the domains of $\varphi$, $\psi$, and $\omega$.
  Let $\Xi(\cdot,\cdot)$ be the symmetric bilinear form with $\Xi(v,v)=\Xi_z^M(v)$ (namely the polarisation of $\Xi_z^M(v)$).
  As $\Xi_z^M(v+\kappa c)=\Xi_z^M(v)+2\kappa\,\Xi(v,c)+\kappa^2\,\Xi(c,c)$, it suffices to show that $\Xi(v,c)=0$ for every $v$,
  which implies that $\Xi(c,c)=0$ as well.

Let $K$ be a $z$-avoiding coline.
If $p\in K$, then $c^{(p)}$ vanishes at $K$ and at every $H\in\Hy_K$, so the term $b(M|K)B_K(\varphi,\psi)$ contributes zero to $\Xi(v,c)$.
If $p\notin K$, then $c^{(p)}(K)=1$, and $H_K\defeq\cl(K+p)$ is the unique member of $\Hy_K$ with $c^{(p)}(H_K)=0$ by \Cref{lem:coline-hyperplanes}, so the term contributes
\begin{align*}
  b(M|K)\Bigl(\sum_{H\in\Hy_K}\bigl(\varphi(H)-\psi(K)\bigr)\bigl(c^{(p)}(H)-1\bigr)-\psi(K)\Bigr)=-b(M|K)\varphi(H_K).
\end{align*}
Let $H$ be a hyperplane such that $p\in H$.
The hyperplanes of $M|H$ that avoid $p$ are the colines $K$ with $p\notin K$ and $H_K=H$.
Hence, summing over all $z$-avoiding colines $K$ and regrouping by $H=H_K$ (which always contains $p$), the coline sum $\sum_{K\in\Co(M):\,z\notin K}b(M|K)B_K(\varphi,\psi)$ contributes
\begin{align*}
  -\sum_{H\in\Hy(M):\,p\in H}\varphi(H)\sum_{K\in\Hy(M|H):\,z,p\notin K}b(M|K)
\end{align*}
to $\Xi(v,c)$.

Moreover, $\overline{c^{(p)}}=1$ by~\eqref{eq:pf-bar-phi} and the hyperplane identity~\eqref{eq:hyperplane-identity}.
Thus the contribution of the term $b(M)\,\overline\varphi^2$ to $\Xi(v,c)$ is $b(M)\,\overline\varphi\,\overline{c^{(p)}}=\sum_{H\in\Hy(M)}b(M|H)\varphi(H)$, and $m_H=0$ for every hyperplane $H$ with $z\notin H$.

Collecting the coefficient of each value $\varphi(H)$ in~\eqref{eq:pf-Phi-def} and~\eqref{eq:pf-xi-def} therefore gives
\begin{align*}
  \Xi(v,c)
  &=m_E\bigl(c^{(p)}\omega\bigr)-\sum_{H:\,p\notin H}m_H(\omega)\\*
  &\quad+\sum_H\varphi(H)\Bigl(b(M|H)-\mathbf{1}\{z\notin H\}\,\mathbf{1}\{p\notin H\}\,b(M|H)-m_H\bigl(c^{(p)}\bigr)\\*
  &\qquad\qquad-\mathbf{1}\{p\in H\}\sum_{K\in\Hy(M|H):\,z,p\notin K}b(M|K)\Bigr),
\end{align*}
where $H$ runs over $\Hy(M)$.
The first two terms cancel by \Cref{lem:pf-cut} for $X=E$.

If $p\notin H$, then $c^{(p)}=1$ at every flat $F\le H$, so $m_H(c^{(p)})=m_H(1)=\mathbf{1}\{z\in H\}\,b(M|H)$, and the coefficient of $\varphi(H)$ is zero.

If $p\in H$, then \Cref{lem:pf-cut} for $X=H$ gives
\begin{align*}
  m_H\bigl(c^{(p)}\bigr)=\sum_{K\in\Hy(M|H):\,p\notin K}m_K(1)=\sum_{K\in\Hy(M|H):\,z\in K,\,p\notin K}b(M|K),
\end{align*}
so the coefficient of $\varphi(H)$ is $b(M|H)-\sum_{K\in\Hy(M|H):\,p\notin K}b(M|K)$, which vanishes by the hyperplane identity~\eqref{eq:hyperplane-identity} for $M|H$ and $i=p$.
\end{proof}

For $M$ simple, $q\in E-z$ not a coloop of $M$, and $N\in\{M\del q,M/q\}$.
Recall $\varphi^N$, $\psi^N$, and $\overline\varphi^N$ from \Cref{sec:pf-dc}, and $\omega^N$ from \Cref{sec:pf-weights}.
The key property of the augmented form is the following.

\begin{lemma}\label{lem:pf-deletion-contraction}
Suppose $M$ is simple, and $q\in E-z$ is not a coloop of $M$.
Then
\begin{align*}
  \Xi_z^M(\varphi,\psi,\omega)
  &\ge\Xi_z^{M\del q}\bigl(\varphi^{M\del q},\psi^{M\del q},\omega^{M\del q}\bigr)+\Xi_z^{M/q}\bigl(\varphi^{M/q},\psi^{M/q},\omega^{M/q}\bigr)\\
  &\quad-\frac{b(M\del q)\,b(M/q)}{b(M)}\bigl(\overline\varphi^{M\del q}-\overline\varphi^{M/q}\bigr)^2.
\end{align*}
\end{lemma}

\begin{proof}
By \Cref{lem:pf-phi-dc}\ref{it:dc-phi}, $\Phi_z^M(\varphi,\psi)\ge\Phi_z^{M\del q}(\varphi^{M\del q},\psi^{M\del q})+\Phi_z^{M/q}(\varphi^{M/q},\psi^{M/q})$.
The other terms of~\eqref{eq:pf-xi-def} split as follows.

Since lifts preserve corank, the only flat of $N\in\{M\del q,M/q\}$ that lifts to $E$ is $E(N)=E-q$.
Hence \Cref{lem:pf-split} for $X=E$ and the function $\omega^2$ gives $m_E(\omega^2)=m^{M\del q}_{E-q}((\omega^{M\del q})^2)+m^{M/q}_{E-q}((\omega^{M/q})^2)$, as $(\omega^2)^N=(\omega^N)^2$.

For a $z$-containing hyperplane $H$ of $M$, the flats $H'$ of $N$ with $\ell_N(H')=H$ are $z$-containing hyperplanes of $N$ with $\varphi^N(H')=\varphi(H)$.
Hence multiplying \Cref{lem:pf-split} for $X=H$ by $\varphi(H)$ and summing over $H$ gives
\begin{align*}
  \sum_{H\in\Hy(M):\,z\in H}\varphi(H)\,m_H(\omega)
  =\sum_{N\in\{M\del q,M/q\}}\ \sum_{H'\in\Hy(N):\,z\in H'}\varphi^N(H')\,m^N_{H'}\bigl(\omega^N\bigr).
\end{align*}

Finally, by \Cref{lem:pf-phi-dc}\ref{it:dc-sums}, $b(M)=b(M\del q)+b(M/q)$ and $b(M)\,\overline\varphi=b(M\del q)\,\overline\varphi^{M\del q}+b(M/q)\,\overline\varphi^{M/q}$.
It is straightforward to verify
\begin{align*}
  b(M\del q)\bigl(\overline\varphi^{M\del q}\bigr)^2+b(M/q)\bigl(\overline\varphi^{M/q}\bigr)^2-b(M)\,\overline\varphi^2
  &=b(M\del q)\bigl(\overline\varphi^{M\del q}-\overline\varphi\bigr)^2+b(M/q)\bigl(\overline\varphi^{M/q}-\overline\varphi\bigr)^2\\
  &=\frac{b(M\del q)\,b(M/q)}{b(M)}\bigl(\overline\varphi^{M\del q}-\overline\varphi^{M/q}\bigr)^2.
\end{align*}
Substituting these identities and the inequality for $\Phi_z^M$ into~\eqref{eq:pf-xi-def} proves the lemma.
\end{proof}

Now we are ready to show that $\Xi_z^M(\varphi,\psi,\omega)\ge0$.

\begin{lemma}\label{lem:pf-xi-positive}
Let $M$ be a loopless matroid and let $z\in E$.
Then $\Xi_z^M(\varphi,\psi,\omega)\ge0$ for any $\varphi$ on $\Hy(M)$,  $\psi$ on the $z$-avoiding colines of $M$, and $\omega$ on the $z$-containing flats of $M$.
\end{lemma}

\begin{proof}
We do an induction on $|E|$.

If some element $q\in E-z$ is parallel to another element $p$, let $M'\defeq M\del q$.
Then $M'$ is loopless, contains $z$, and has $|E|-1$ elements.
Since $\cl(\{p\})=\cl(\{q\})$, a flat of $M$ contains $q$ if and only if it contains $p$.
Thus $F\mapsto F-q$ is an isomorphism from $\Lat(M)$ onto $\Lat(M')$ with inverse $F'\mapsto\cl_M(F')$, preserving rank (since $p\in F-q$ spans $q$ whenever $q\in F$) and $z$-containment.
By~\eqref{eq:pf-mobius}, $\Xi_z^M$ depends on $M$ only through $\Lat(M)$, its rank function, and the atom $\cl_M(\{z\})$, so $\Xi_z^M(\varphi,\psi,\omega)$ equals $\Xi_z^{M'}$ evaluated at the functions corresponding to $\varphi$, $\psi$, and $\omega$ under $F\mapsto F-q$.
Hence $\Xi_z^M(\varphi,\psi,\omega)\ge0$ by the induction hypothesis for $M'$.
Therefore we can assume that $M$ is simple.

Suppose next that $M$ is free.
Its flats are all subsets of $E$, and its hyperplanes are the sets $E-e$ for $e\in E$, so $c^{(e)}(E-i)=\mathbf{1}\{e=i\}$ for all $e,i\in E$.
By \Cref{lem:pf-invariance} applied to the avoidance shifts by $-\varphi(E-e)\,c^{(e)}$ for all $e\in E$, we may assume that $\varphi=0$.
Moreover, $b(F,X)=1$ for all flats $F\le X$, since $(M|X)/F$ is free.
Hence~\eqref{eq:pf-a-def} says that $\sum_{F:\,z\in F\subseteq X}a_F=1$ for every set $X$ containing $z$, which gives $a_{\{z\}}=1$ and $a_F=0$ for every other $z$-containing set $F$.
Thus $m_E(\omega^2)=\omega(\{z\})^2$.
The $z$-avoiding colines are the sets $K=E\minus\{z,i\}$ for $i\in E-z$, each with $b(M|K)=1$ and $\Hy_K=\{E-z,E-i\}$.
Hence~\eqref{eq:pf-xi-def} gives
\begin{align*}
  \Xi_z^M(0,\psi,\omega)=\sum_{K\in\Co(M):\,z\notin K}\bigl(2\psi(K)^2-\psi(K)^2\bigr)+\omega(\{z\})^2=\sum_{K\in\Co(M):\,z\notin K}\psi(K)^2+\omega(\{z\})^2\ge0.
\end{align*}

Suppose now that $M$ is simple and not free, and let $q\in E-z$ lie in a circuit of $M$, which exists since every circuit of $M$ has at least two elements.
Then $q$ is not a coloop of $M$, and both $M\del q$ and $M/q$ are loopless, contain $z$, and have $|E|-1$ elements.
We claim that there is an avoidance shift by $\lambda c^{(q)}$ for some $\lambda$ that makes $\overline\varphi^{M\del q}=\overline\varphi^{M/q}$,
which finishes the proof by applying \Cref{lem:pf-deletion-contraction} with $q$ and \Cref{lem:pf-invariance}.

To see the claim, every hyperplane $\ell_{M/q}(H')=H'+q$ lifted from $M/q$ contains $q$, so shifting by $\lambda c^{(q)}$ does not change $\varphi^{M/q}$ or $\overline\varphi^{M/q}$.
On the other hand, by~\eqref{eq:pf-bar-phi} and the hyperplane identity~\eqref{eq:hyperplane-identity}, this shift adds $\lambda$ to $\overline\varphi$, and hence, by \Cref{lem:pf-phi-dc}\ref{it:dc-sums}, adds $\lambda b(M)/b(M\del q)$ to $\overline\varphi^{M\del q}$.
Choosing $\lambda\defeq\frac{b(M\del q)}{b(M)}(\overline\varphi^{M/q}-\overline\varphi^{M\del q})$ therefore makes $\overline\varphi^{M\del q}=\overline\varphi^{M/q}$ after the shift.
\end{proof}

As remarked before, by~\eqref{eq:pf-xi-centred},
\Cref{lem:hyperplane-coline} follows directly from \Cref{lem:pf-xi-positive} for the constant function $\omega=\overline\varphi$.

\begin{remark}[A Hodge-theoretic proof]\label{rem:hodge}
  The first version of the proof for \Cref{lem:hyperplane-coline}, produced by AI, relies heavily on the combinatorial Hodge theory.
  The proof we give above is elementary and self-contained.
  For readers interested and/or familiar with that theory, here is a AI-written brief overview of that proof.

  Suppose $r(M)\ge3$.
  In the degree-one Chow ring of $M$~\cite{AHK18}, pairing degree-one classes against the top Chern class of the dual tautological subbundle~\cite{BEST23} of the rank-$(r(M)-3)$ truncation of $M/z$ (with $z$ added back as a loop) defines a symmetric bilinear form with at most one positive eigenvalue, by the Hodge--Riemann relations in degree one~\cite[Theorem~1.4]{AHK18} for $r(M)=3$, and by~\cite[Example~1.3]{LS26} together with the K\"ahler package of~\cite[Example~3.10]{LP26} for $r(M)\ge4$.
Using intersection-number computations from~\cite{BEST23}, $\Phi_z^M(\varphi,\psi)$ for $z$-centred $\varphi$ can be written as the negative of this form on a class orthogonal to a positive-norm class, plus nonnegative squares weighted by Crapo's beta invariants~\cite[Theorem~II]{Cra67}.
\end{remark}

\bibliographystyle{alpha}
\bibliography{refs}
\end{document}